\documentclass[amsthm]{autart}

\usepackage{amsmath,amssymb,mathtools}
\usepackage{graphicx}
\usepackage{enumitem}
\usepackage{longtable,array} 
\usepackage{xcolor}

\newcommand{\Rd}[1]{{\color{red}#1}}
\newcommand{\Bl}[1]{{\color{blue}#1}}

\theoremstyle{plain}
\newtheorem{theorem}{Theorem}
\newtheorem{lemma}{Lemma}

\newtheorem{proposition}{Proposition}

\theoremstyle{plain}

\theoremstyle{definition}
\newtheorem{remarkx}{Remark}
\newenvironment{remark}[1][]{\begin{remarkx}[#1]\rm\pushQED{\qed}}{\popQED\end{remarkx}}

\usepackage[colorlinks=true,linkcolor=blue,citecolor=blue,urlcolor=blue,bookmarks=false]{hyperref}
\let\NoHyper\relax 

\newcommand{\ip}[2]{\langle #1,#2\rangle}
\newcommand{\Z}{J}

\allowdisplaybreaks
\begin{document}

\date{}
\begin{frontmatter}

\title{Stabilization of Rayleigh--Plateau Instability\\ of Liquid Jets
and Liquid Bridges}

\author[UCSD]{Miroslav Krstic}

\address[UCSD]{Department of Mechanical and Aerospace Engineering,
University of California, San Diego, La Jolla, CA 92093-0411, USA}

\begin{abstract}
Surface tension breaks a liquid jet into drops and limits the length
of a liquid bridge between two discs. The jet obeys the Saint-Venant
equations with gravity of the opposite sign: the pressure of the
circumferential curvature of the jet surface enters where gravity
does, and it is destabilizing. The axial curvature adds a third
spatial derivative, and the model is no longer hyperbolic. Relative
to the Kuramoto--Sivashinsky equation, the jet retains the competing
second and fourth spatial derivatives but introduces a second
material derivative in time, mean flow, and viscous damping, so that
the eigenvalues that the designs need to move are oscillatory and,
without viscosity, infinitely many. This Rayleigh--Plateau instability is stabilized at
any prescribed decay rate, at every length and mean speed: for the
inviscid model by Fredholm backstepping, and for the viscous
model by feedback of finitely many modes. Fredholm backstepping reduces
the unstable jet flow to an axially moving Euler--Bernoulli beam with
viscous damping, as a target. The two inputs are the velocity at which the nozzle opens and
closes and the axial speed of the liquid at the nozzle; for the
bridge, the rate of change of the radius and the axial speed at one
disc. In simulations of the nonlinear
model, a jet that pinches off under feedback of the speed alone
recovers under feedback of both inputs.
\end{abstract}

\end{frontmatter}


\section{Introduction}

A liquid jet of radius $R_0$ breaks into drops because surface tension
amplifies axisymmetric disturbances of wavelength longer than the
circumference $2\pi R_0$ \cite{rayleigh}. This paper designs feedback
laws, acting at the nozzle, that make the uniform jet exponentially
stable with a decay rate assigned in advance.

The linearized slender-jet model has three relatives in boundary
control. Relative to the linearized Saint-Venant model, the jet model
has a pressure term of the opposite sign and a third spatial derivative,
both due to surface tension. Relative to the linearized
Kuramoto--Sivashinsky model, the jet model is of second order in time.
Relative to the Euler--Bernoulli beam, for which rapid stabilization by
backstepping is given in \cite{sgk}, the jet model has a destabilizing
second spatial derivative, a mean flow, and viscosity. The liquid
bridge between two discs is the case of zero mean flow.

The instability of the jet was analyzed by Rayleigh \cite{rayleigh}.
The slender-jet equations of this paper are those of Eggers and Dupont
\cite{eggers}, and the physics of jets is reviewed in
\cite{eggersvillermaux}. The stability of liquid bridges is reviewed
in \cite{meseguer}. Bridges longer than their circumference have been
stabilized in experiments, by feedback from the shape of the bridge to
acoustic radiation pressure \cite{marrlyon97} and to electrostatic
stresses \cite{marrlyon00} on the surface of the bridge.

Rapid stabilization is stabilization with a decay rate assigned in
advance. For time-reversible linear systems with boundary inputs it is
obtained by the Gramian approach of Komornik \cite{komornik}. For the
Euler--Bernoulli beam with two inputs at one boundary, \cite{sgk} gives
explicit feedback laws by a transformation with Volterra and Fredholm
integrals, and the target system has the eigenvalues of the beam
shifted to the left. Fredholm transformations were introduced by
Coron and L\"u for the Korteweg--de Vries equation \cite{coronlu14}
and for the Kuramoto--Sivashinsky equation \cite{coronlu15}, the
latter with one boundary input under a restriction on the
anti-diffusion coefficient, and they are extended to the linearized
capillary-gravity water waves in \cite{ghxz}. With two boundary
inputs, \cite{bks} removes the restriction: a pre-feedback through one
input makes the plant controllable, and Fredholm backstepping through
the other input assigns the decay rate. In
Theorem~\ref{thm:inviscid} a low-mode feedback of finite rank through
both inputs moves the eigenvalues that are not simple, Fredholm
backstepping moves the simple ones, and the target is the jet without
the destabilizing pressure term, with every eigenvalue shifted and
with neither feedback in it. Backstepping for partial
differential equations is surveyed in \cite{survey}.

Boundary feedback for the Saint-Venant equations is treated in the
monograph \cite{bastincoron}. For the linearized
Saint-Venant--Exner model, which is a hyperbolic system of first
order, \cite{diagne} gives backstepping feedback at the downstream
gate in the subcritical and supercritical regimes. Surface tension adds a fourth spatial derivative
to the equation of the liquid level. For the linearized viscous
liquid with surface tension in a moving tank, \cite{kk} designs the
tank acceleration from a control Lyapunov functional and proves
exponential stability with a decay rate that is not assignable; rapid
stabilization is listed in \cite{kk} as open. The level equation of
\cite{kk} differs from \eqref{eq:second-order} with $U=0$ in the sign
of the second spatial derivative: gravity stabilizes the liquid in the
tank, and surface tension destabilizes the jet.

The paper has three contributions.

\begin{itemize}
\item \textbf{Stabilization of capillary breakup by actuation at
one boundary.}
The liquid-bridge experiments of \cite{marrlyon97,marrlyon00}
suppress the instability through stresses applied along the free
surface. Here two inputs at one supporting disc, the rate of change
of its radius and its axial speed, assign the decay rate of the linearized bridge, including
bridges longer than their capillary stability limit. The same two
inputs, at the nozzle, stabilize a moving liquid jet. The second
input is necessary for the bridge at every length, because the speed
input does not change the radius at the disc.

\item \textbf{Fredholm backstepping for capillary dynamics of second
order in time.}
The Kuramoto--Sivashinsky designs of \cite{bks,coronlu15} treat
an equation of first order in time with competing second and
fourth spatial derivatives. The jet model has the same two spatial
terms and a second material derivative in time. For the inviscid
liquid, a low-mode feedback and a Fredholm transformation are
constructed for this coupled system of radius and velocity; the
target is the open-loop model without the destabilizing pressure
term, with all eigenvalues shifted by an assigned amount.
Relative to the rapid stabilization of the Euler--Bernoulli beam in
\cite{sgk}, the model also includes destabilizing compression and
mean flow.

\item \textbf{Rapid stabilization of capillary flow with
destabilizing pressure.}
In the Saint-Venant models of \cite{bastincoron,diagne},
gravity provides a restoring pressure. In the jet model the pressure
has the opposite sign, and the axial curvature of the surface adds a
third spatial derivative. The viscous liquid--tank design with
surface tension in \cite{kk} gives exponential stability at a rate
that is not assignable. Here the rate is assigned, with two inputs at
one boundary, for the viscous jet and bridge by feedback of finitely many
spectral coordinates, because viscosity leaves finitely many
eigenvalues to the right of any vertical line.
\end{itemize}

Theorems~\ref{thm:inviscid} and \ref{thm:bridge} are for the inviscid
jet and the inviscid bridge, and Theorem~\ref{thm:viscous} is for the
viscous liquid. They hold for every length and, for the jet, every
mean speed. The theorems are for the linearized model; the nonlinear
model is tested in simulation.

The proofs of this paper use Riesz bases of eigenvectors. For beam
equations with boundary feedback the Riesz basis property is obtained
in \cite{guoyu} by comparison with a reference operator, and bounded
perturbations are covered by the theorem of Schwartz \cite{schwartz}.
The low-mode feedback exists by the theorem of Rosenbrock
\cite{rosenbrock}, which characterizes the matrices that state
feedback reaches from a controllable pair, up to similarity, and thus
the targets that are reachable.
The feedback of finite rank for the viscous jet follows the
stabilization of parabolic systems through finitely many eigenvalues,
reviewed in \cite{russell}.

\section{Model}

\subsection{Jet in physical variables}

Let $R(x,t)$ be the radius and $v(x,t)$ the axial velocity of the jet at
the distance $x$ from the nozzle and the time $t$. Let $\rho$, $\nu$,
and $\gamma$ be the density, the kinematic viscosity, and the surface
tension. The slender-jet model \cite{eggers}, without gravity, is
\begin{subequations}
\begin{align}
\left(R^2\right)_t + \left(R^2 v\right)_x &= 0, \label{eq:nl-mass}\\
v_t + v\,v_x &= \frac{3\nu}{R^2}\left(R^2 v_x\right)_x
 - \frac{\gamma}{\rho}\,\kappa_x, \label{eq:nl-mom}\\
\kappa &= \frac{1}{R\left(1+R_x^2\right)^{1/2}}
 - \frac{R_{xx}}{\left(1+R_x^2\right)^{3/2}}. \label{eq:nl-curv}
\end{align}
\end{subequations}
The uniform jet $R=R_0$, $v=U$ is an equilibrium. With
$\eta = R-R_0$, with $v$ denoting from here on the deviation of the
velocity from $U$, and with
\begin{equation}
D = \partial_t + U\partial_x , \qquad c^2 = \frac{\gamma}{2\rho R_0},
\label{eq:c}
\end{equation}
the linearization of \eqref{eq:nl-mass}--\eqref{eq:nl-curv} is
\begin{subequations}
\begin{align}
D\eta &= -\frac{R_0}{2}\,v_x, \label{eq:lin-mass}\\
Dv &= 3\nu\,v_{xx} \Rd{{}+ \frac{\gamma}{\rho R_0^2}\,\eta_x}
 \Rd{{}+ \frac{\gamma}{\rho}\,\eta_{xxx}}.
\label{eq:lin-mom}
\end{align}
\end{subequations}
Elimination of $v$ gives
\begin{equation}
D^{\Bl{2}}\eta = \Bl{3\nu\,D\eta_{xx}} - c^2\eta_{xx} - c^2R_0^2\,\eta_{xxxx}.
\label{eq:second-order}
\end{equation}

\subsection{Models extended by jet model}

\emph{Linearized Saint-Venant model.} For a liquid layer of
equilibrium depth $h_0$ and equilibrium velocity $U$, with depth
perturbation $\eta$, velocity perturbation $v$, gravity $g$ acting
across the layer, and viscosity $\nu_{\rm s}$, and without wall
friction, bottom slope, and surface tension, the linearized
Saint-Venant model is
\begin{subequations}
\begin{align}
D\eta &= -h_0\,v_x, \label{eq:sv-mass}\\
Dv &= \nu_{\rm s}\,v_{xx} - g\,\eta_x. \label{eq:sv-mom}
\end{align}
\end{subequations}
The case $\nu_{\rm s}=0$ is the water part of the model in
\cite{diagne}. The terms in red in \eqref{eq:lin-mom} are absent from
\eqref{eq:sv-mom}. Both are due to surface tension. The term
$\frac{\gamma}{\rho R_0^2}\eta_x$ is due to the curvature of the
surface around the jet; it has the form of the gravity term of
\eqref{eq:sv-mom} with the sign reversed, and it makes the jet
unstable. The term $\frac{\gamma}{\rho}\eta_{xxx}$ is due to the
curvature of the surface along the jet.

\begin{figure}[t]
\centering
\includegraphics[width=0.9\columnwidth]{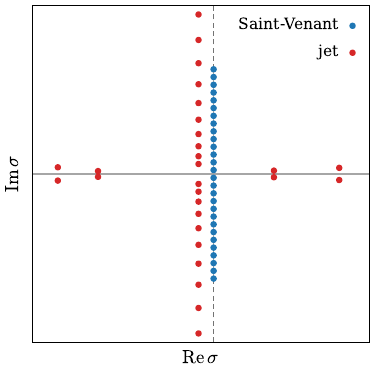}
\caption{Structure of the eigenvalues of the two inviscid models
(schematic), with $28$ eigenvalues shown for each. Saint-Venant model
\eqref{eq:sv-mass}, \eqref{eq:sv-mom} with $\nu_{\rm s}=0$ (blue):
imaginary parts proportional to the index $n$. Jet with $\nu=0$ (red):
$20$ eigenvalues with imaginary parts proportional to $n^2$, and $8$
low eigenvalues, $4$ of them unstable.}
\label{fig:eigs}
\end{figure}

Figure~\ref{fig:eigs} shows the structure of the eigenvalues of the
two models without viscosity, $\nu_{\rm s}=0$ and $\nu=0$. Those of
the Saint-Venant model grow linearly with the index. Those of the
jet grow quadratically with the index, which is
due to the term $\frac{\gamma}{\rho}\eta_{xxx}$, and the low ones
include unstable eigenvalues, which are due to the term
$\frac{\gamma}{\rho R_0^2}\eta_x$.

\emph{Linearized Kuramoto--Sivashinsky model.} With $D_0=\partial_t$
and with coefficients $k_2>0$ and $k_4>0$, the linearized
Kuramoto--Sivashinsky model is
\begin{equation}
D_0\eta = -k_2\,\eta_{xx} - k_4\,\eta_{xxxx}. \label{eq:ks}
\end{equation}
The exponent and the term in blue in \eqref{eq:second-order} are absent
from \eqref{eq:ks}: the jet model is of second order in time, and it
has the structural damping term $3\nu D\eta_{xx}$. The operator $D$
stands in \eqref{eq:second-order} where \eqref{eq:ks} has $D_0$.

\subsection{Inputs, boundary conditions, and state}

The jet occupies $0<x<L$. The two inputs are the velocity at which
the nozzle opens and closes, $\eta_t(0,t)$, and the axial speed of
the liquid at the nozzle, $v(0,t)$. At the exit,
\begin{equation}
v_x(L,t) = 0, \qquad \eta_{xx}(L,t) = 0, \label{eq:pbc3}
\end{equation}
which state that the jet leaves the interval without stretching and
without curvature. For the liquid bridge, $U=0$, the liquid is held
between the actuated disc at $x=0$ and a passive disc at $x=L$, and
\eqref{eq:pbc3} is replaced by
\begin{equation}
\eta(L,t) = 0, \qquad v(L,t) = 0. \label{eq:pbcb1}
\end{equation}
The state is
\begin{equation}
X(t) = \big(\eta_x(\cdot,t),\ v(\cdot,t),\ \eta(0,t)\big) \label{eq:X}
\end{equation}
in the space $H$ with the inner product
\begin{equation}
\ip{X}{Y} = \frac{1}{R_0}\int_0^L\Big(X_1\overline{Y_1}
 + \frac{X_2\overline{Y_2}}{4c^2}\Big)dx + \frac{X_3\overline{Y_3}}{R_0^2}.
\label{eq:ipH}
\end{equation}
For the bridge the third component is omitted, because
$\eta(0,t)=-\int_0^L\eta_x\,dx$. For a bounded linear map
$K:H\to\mathbb{C}^2$, let $\mathcal{A}_K$ denote the operator of the
system \eqref{eq:lin-mass}, \eqref{eq:lin-mom} with the conditions at
$x=L$ and with the feedback
$(\eta_t(0,t),v(0,t))^{\!\top}=KX(t)$, so that the closed loop is
$\dot X=\mathcal{A}_KX$.
For $K=0$ both inputs are zero, and $\mathcal{A}_0$ is the open-loop
operator. With $X=(X_1,X_2,X_3)$,
\begin{subequations}
\begin{align}
(\mathcal{A}_0X)_1 &= -UX_1' - \frac{R_0}{2}X_2'', \label{eq:A0-1}\\
(\mathcal{A}_0X)_2 &= -UX_2' + 3\nu X_2''
 + \frac{\gamma}{\rho R_0^2}X_1 \nonumber\\
&\quad + \frac{\gamma}{\rho}X_1'', \label{eq:A0-2}\\
(\mathcal{A}_0X)_3 &= 0, \label{eq:A0-3}
\end{align}
\end{subequations}
for $X_1,X_2\in H^2(0,L)$ that satisfy
\begin{subequations}
\begin{align}
X_2(0) &= 0, &
UX_1(0)+\frac{R_0}{2}X_2'(0) &= 0, \label{eq:A0-dom0}\\
X_1'(L) &= 0, &
X_2'(L) &= 0. \label{eq:A0-domL}
\end{align}
\end{subequations}
The conditions \eqref{eq:A0-dom0} are $v(0,t)=0$ and $\eta_t(0,t)=0$,
the second by \eqref{eq:lin-mass} at $x=0$. For the bridge,
\eqref{eq:A0-dom0}, \eqref{eq:A0-domL} are replaced by
\begin{equation}
X_2(0)=X_2'(0)=X_2(L)=X_2'(L)=0. \label{eq:A0-bridge}
\end{equation}
For $\nu=0$, let $\mathcal{A}_{\rm r}$ denote the operator
$\mathcal{A}_0$ without the term $\frac{\gamma}{\rho R_0^2}X_1$ in
\eqref{eq:A0-2}, which is the term of the pressure of the
circumferential curvature, on the same domain.

\subsection{Scaled variables and operators}

The proofs use scaled variables. Lengths are measured in units of $R_0$, times in units of $R_0/c$, and
velocities in units of $c$. The states and the viscosity parameter are
\begin{equation}
e = \eta_x, \qquad w = \frac{v}{2}, \qquad a(t) = \eta(0,t), \qquad
\mu = \frac{3\nu}{R_0c}. \label{eq:scaled}
\end{equation}
In the scaled variables the length of the jet is again denoted $L$, and the inputs are
\begin{equation}
u_1(t) = \eta_t(0,t), \qquad u_2(t) = w(0,t). \label{eq:inputs}
\end{equation}
The model \eqref{eq:lin-mass}, \eqref{eq:lin-mom} becomes
\begin{subequations}
\begin{align}
e_t + Ue_x &= -w_{xx}, \label{eq:e}\\
w_t + Uw_x &= \mu\,w_{xx} + e + e_{xx}, \label{eq:w}\\
\dot a &= u_1, \label{eq:a}
\end{align}
\end{subequations}
with the boundary conditions
\begin{subequations}
\begin{align}
w(0,t) &= u_2(t), \label{eq:bc1}\\
w_x(0,t) + Ue(0,t) &= -u_1(t), \label{eq:bc2}\\
w_x(L,t) &= 0, \label{eq:bc3}\\
e_x(L,t) &= 0. \label{eq:bc4}
\end{align}
\end{subequations}
Condition \eqref{eq:bc2} is \eqref{eq:lin-mass} evaluated at $x=0$.
Conditions \eqref{eq:bc3}, \eqref{eq:bc4} state that the jet leaves the
interval without stretching and without curvature. For $U>0$ the state
is
\begin{equation}
X(t) = \big(e(\cdot,t),\ w(\cdot,t),\ a(t)\big) \label{eq:Xs}
\end{equation}
in $L^2(0,L)^2\times\mathbb{C}$, and the scaling is an isometry of $H$
with \eqref{eq:ipH} onto this space. The scaled inputs
are $u_1=\eta_t(0,t)/c$ and $u_2=v(0,t)/(2c)$ in physical terms.

For the liquid bridge, $U=0$, the conditions \eqref{eq:bc3}, \eqref{eq:bc4} are replaced by
\begin{equation}
w(L,t) = 0, \qquad w_x(L,t) = 0. \label{eq:bcb1}
\end{equation}
The state is
\begin{equation}
X(t) = \big(e(\cdot,t),\ w(\cdot,t)\big) \label{eq:Xb}
\end{equation}
in $L^2(0,L)^2$, and
$a(t) = -\int_0^L e(x,t)\,dx$ is not an independent state.

Let $A_{\rm m}$ denote the differential expression on the right of
\eqref{eq:e}--\eqref{eq:a} with $u_1=0$ in \eqref{eq:a}, acting on
$e,w\in H^2(0,L)$ that satisfy the conditions at $x=L$. Let
\begin{equation}
\Gamma X = \begin{pmatrix} -w_x(0)-Ue(0)\\ w(0)\end{pmatrix}
\label{eq:Gamma}
\end{equation}
so that \eqref{eq:bc1}, \eqref{eq:bc2} read $\Gamma X = u$ with
$u=(u_1,u_2)^{\!\top}$. The open-loop operator $A$ is the restriction
of $A_{\rm m}$ to $\Gamma X=0$. For a bounded linear map
$K:H\to\mathbb{C}^2$, the closed-loop operator $A_K$ is $A_{\rm m}X + EKX$ on the domain
$\Gamma X = KX$, where $E\xi=(0,0,\xi_1)$, and $E=0$ for the bridge. Under the scaling, $\mathcal{A}_K$ corresponds to
$(c/R_0)A_{K'}$ with $K'=\mathrm{diag}(1/c,\,1/(2c))K$.

\section{Controllers and main results}

\subsection{Inviscid jet: pressure removed and all eigenvalues shifted}

\begin{theorem}[Two inputs at nozzle assign any decay rate to inviscid jet]\label{thm:inviscid}
Let $\nu=0$, $U>0$, $L>0$, and $\lambda>0$, with the conditions
\eqref{eq:pbc3} at the exit, and let
$\lambda_1\ge\lambda$ be different from $\sigma^{\rm r}-\sigma$ for all
eigenvalues $\sigma$ of the open-loop operator $\mathcal{A}_0$ and
$\sigma^{\rm r}$ of the operator $\mathcal{A}_{\rm r}$ without the
pressure term, which excludes countably many values. There exist
vectors $g_1,\dots,g_N\in\mathbb{C}^2$ and a vector
$d\in\mathbb{R}^2$ with $b_n\ne0$ for all $n$ such that the feedback
\begin{equation}
\begin{pmatrix}\eta_t(0,t)\\ v(0,t)\end{pmatrix}
 = K_0X(t) + d\,\ip{X(t)}{k}
\label{eq:plaw}
\end{equation}
of the state \eqref{eq:X}, with
\begin{subequations}
\begin{align}
K_0X(t) &= \sum_{i=1}^{N} g_i\,\ip{X(t)}{\psi_i^0},
\label{eq:K0form}\\
k &= \sum_{n\in\Z}\overline{\left(\frac{\kappa_n}{b_n}\right)}\,\psi_n,
\label{eq:pk}\\
\kappa_n &= -(\sigma_n-\nu_n)\prod_{k\ne n}
\frac{\sigma_n-\nu_k}{\sigma_n-\sigma_k},
\label{eq:pkappa}\\
\nu_n &= \sigma_n^{\rm r}-\lambda_1, \label{eq:pnu}
\end{align}
\end{subequations}
gives a closed-loop operator that generates a strongly continuous
semigroup on $H$, and every solution satisfies
\begin{equation}
\|X(t)\| \le M e^{-\lambda t}\|X(0)\|, \qquad t\ge0,
\label{eq:pdecay}
\end{equation}
with a constant $M$ independent of $X(0)$. For real $\eta$ and $v$
the right side of \eqref{eq:plaw} is real, and the series
\eqref{eq:pk} converges in $H$. In \eqref{eq:K0form}--\eqref{eq:pnu},
\begin{itemize}
\item $\psi_1^0,\dots,\psi_N^0$ are root vectors of $\mathcal{A}_0^*$
for a finite set of eigenvalues of $\mathcal{A}_0$, closed under
conjugation, that contains every eigenvalue that is not simple;
\item $A_N^{\rm r}$ is the matrix of $\mathcal{A}_{\rm r}$ on the root
subspace of a finite set of its eigenvalues, closed under conjugation
and of the same total multiplicity $N$, that contains every eigenvalue
that is not simple; if all eigenvalues of both operators are simple,
the two sets may be empty, and then $K_0=0$;
\item $z=(\ip{X}{\psi_1^0},\dots,\ip{X}{\psi_N^0})$ satisfies
$\dot z=A_Nz+B_N(\eta_t(0,t),v(0,t))^{\!\top}$, and $g_1,\dots,g_N$
are the columns of a matrix $\hat K_0$ for which $A_N+B_N\hat K_0$ is
similar to $A_N^{\rm r}-\lambda_1I$;
\item $\sigma_n$, $n\in\Z$, are the remaining eigenvalues of
$\mathcal{A}_0$, which are simple and are also eigenvalues of
$\mathcal{A}_{K_0}$, the operator of the jet under the feedback
$K_0X$ alone, and $\sigma_n^{\rm r}$, $n\in\Z$, are the remaining
eigenvalues of $\mathcal{A}_{\rm r}$, which are simple, indexed so that
$\sigma_n-\sigma_n^{\rm r}$ is bounded;
\item $\psi_n=(p_n,q_n,r_n)$ is an eigenvector of
$\mathcal{A}_{K_0}^*$ for the eigenvalue $\bar\sigma_n$;
\item $b_n$ is the number
\begin{equation}
b_n = d_1\Big(\frac{\overline{r_n}}{R_0^2}
 - \frac{\overline{p_n(0)}}{R_0}\Big)
 - \frac{d_2}{2}\,\overline{p_n'(0)}.
\label{eq:pbn}
\end{equation}
\end{itemize}
\end{theorem}

\begin{remark}[Target system and Lyapunov function]\label{rem:target}
Under the feedback of Theorem~\ref{thm:inviscid}, the transformation
\begin{subequations}
\begin{align}
\check X &= \check TX \nonumber\\
&= \sum_{m\in\Z}\xi_m\,\phi_m^{\rm r}
 + \Phi_{\rm r}P^{-1}\Big(z-\sum_{m\in\Z}r_m\,\xi_m\Big), \label{eq:pT}\\
\xi_m &= \sum_{n\in\Z}\rho_{mn}\,\ip{X}{\psi_n}, \label{eq:pxi}\\
\rho_{mn} &= \frac{\pi_m\,\kappa_n\,b_m}
{b_n\,(\nu_m-\sigma_n)}, \label{eq:prho}\\
\pi_m &= \prod_{k\ne m}\frac{\nu_m-\sigma_k}{\nu_m-\nu_k},
\label{eq:ppi}\\
r_m &= \frac{\sigma_m-\nu_m}{b_m}\big(\tilde A_N-\nu_m\big)^{-1}B_Nd
\label{eq:prm}
\end{align}
\end{subequations}
is bounded on $H$ with bounded inverse, and the components of
\begin{equation}
\check X(t) = \big(\check\eta_x(\cdot,t),\ \check v(\cdot,t),\
\check\eta(0,t)\big) \label{eq:Xcheck}
\end{equation}
satisfy the target system
\begin{subequations}
\begin{align}
(D+\lambda_1)\,\check\eta &= -\frac{R_0}{2}\,\check v_x,
\label{eq:pt-mass}\\
(D+\lambda_1)\,\check v &= \frac{\gamma}{\rho}\,\check\eta_{xxx},
\label{eq:pt-mom}
\end{align}
\end{subequations}
with the boundary conditions
\begin{subequations}
\begin{align}
\check v(0,t) &= 0, \label{eq:pt-bc1}\\
\frac{R_0}{2}\,\check v_x(0,t) + U\check\eta_x(0,t) &= 0, \label{eq:pt-bc2}\\
\check v_x(L,t) &= 0, \label{eq:pt-bc3}\\
\check\eta_{xx}(L,t) &= 0. \label{eq:pt-bc4}
\end{align}
\end{subequations}
This is the inviscid jet model \eqref{eq:lin-mass}, \eqref{eq:lin-mom}
with $D$ replaced by $D+\lambda_1$, without the pressure term
$\frac{\gamma}{\rho R_0^2}\eta_x$, and with zero inputs at the nozzle.
The function
\begin{equation}
V(t) = \frac{1}{R_0}\int_0^L\Big(\check\eta_x(x,t)^2
 + \frac{\check v(x,t)^2}{4c^2}\Big)dx + \frac{\check\eta(0,t)^2}{R_0^2}
\label{eq:V}
\end{equation}
satisfies
\begin{equation}
\dot V = -2\lambda_1V - \tfrac{U}{R_0}\Big(\check\eta_x(L,t)^2+\check\eta_x(0,t)^2
 +\tfrac{\check v(L,t)^2}{4c^2}\Big) \label{eq:Vdot}
\end{equation}
and
\begin{equation}
V(t) \le e^{-2\lambda_1 t}\,V(0), \qquad t\ge0. \label{eq:Vdecay}
\end{equation}
Here $\phi_m^{\rm r}$ is an eigenvector of $\mathcal{A}_{\rm r}$ for
$\sigma_m^{\rm r}$, with norms bounded above and below,
$\Phi_{\rm r}z=\sum_iz_i\phi_i^{\rm r}$ with the root vectors
$\phi_i^{\rm r}$ of $\mathcal{A}_{\rm r}$ in which $A_N^{\rm r}$ is
written, $\tilde A_N=A_N+B_N\hat K_0$,
and $P$ is a matrix with $\tilde A_NP=P(A_N^{\rm r}-\lambda_1I)$.
Elimination of $\check v$ gives
\begin{equation}
(D+\lambda_1)^2\,\check\eta = - c^2R_0^2\,\check\eta_{xxxx}. \label{eq:pt-second}
\end{equation}
Equation \eqref{eq:pt-second} is an axially moving Euler--Bernoulli
beam with the viscous damping $2\lambda_1D\check\eta$ and the
stiffness $\lambda_1^2\check\eta$; for the bridge, $U=0$, it is the
target of \cite{sgk}.
Neither feedback, $K_0X$ or $d\,\ip{X}{k}$, remains in the target.
The statements of this remark are proved in
Section~\ref{sec:proof-inviscid} together with
Theorem~\ref{thm:inviscid}.
\end{remark}

The gains are computed as follows.
\begin{enumerate}
\item Compute the eigenvalues of $\mathcal{A}_0$ and of
$\mathcal{A}_{\rm r}$. Choose two finite sets of them, closed under
conjugation and of the same total multiplicity $N$, that contain every
eigenvalue of $\mathcal{A}_0$ and of $\mathcal{A}_{\rm r}$ that is not
simple. If all eigenvalues are simple, the sets may be empty, and then
$K_0=0$.
\item Choose $\lambda_1\ge\lambda$ different from the differences
$\sigma^{\rm r}-\sigma$ of the eigenvalues.
\item Compute $A_N$, $B_N$, $A_N^{\rm r}$, and a matrix $\hat K_0$ for
which $A_N+B_N\hat K_0$ is similar to $A_N^{\rm r}-\lambda_1I$; such a
matrix exists by Lemma~\ref{lem:prestab}. If $A_N^{\rm r}$ is
diagonalizable with the eigenvalues $\sigma_i^{\rm r}$, then
$\hat K_0=[c_1\,\cdots\,c_N][v_1\,\cdots\,v_N]^{-1}$ with
$v_i=(\sigma_i^{\rm r}-\lambda_1-A_N)^{-1}B_Nc_i$ qualifies, for all
$c_i\in\mathbb{C}^2$ for which $v_1,\dots,v_N$ are independent.
\item Choose $d$ with $b_n\ne0$ for all $n$; by
Lemma~\ref{lem:prestab} every $d$ with $d_2\neq0$ outside a countable set
of directions qualifies.
\item Compute $\kappa_n$ from \eqref{eq:pkappa} and the gain $k$ from \eqref{eq:pk}.
\end{enumerate}
For $U=1.5\,c$ and $L=24\,R_0$, all eigenvalues of $\mathcal{A}_0$ and
of $\mathcal{A}_{\rm r}$ are simple by computation, and $K_0=0$.

The inner products in \eqref{eq:K0form} are computed from $\eta$ and
$v$ without differentiation in $x$. For a root vector
$\psi=(p,q,r)$ of $\mathcal{A}_0^*$, the functions $p$ and $q$ are
smooth, and integration by parts in \eqref{eq:ipH} gives
\begin{align}
\ip{X(t)}{\psi} ={}& \frac{\eta(L,t)\,\overline{p(L)}
 - \eta(0,t)\,\overline{p(0)}}{R_0} \nonumber\\
 &- \frac{1}{R_0}\int_0^L\eta(x,t)\,\overline{p'(x)}\,dx \nonumber\\
 &+ \frac{1}{R_0}\int_0^L\frac{v(x,t)\,\overline{q(x)}}{4c^2}\,dx
 + \frac{\eta(0,t)\,\overline{r}}{R_0^2}. \label{eq:byparts}
\end{align}
The same formula applies to the coordinates $z$ of
Theorem~\ref{thm:viscous}.

\subsection{Inviscid bridge}

\begin{theorem}[Two inputs at one disc assign any decay rate to inviscid bridge]\label{thm:bridge}
Let $\nu=0$, $U=0$, $L>0$, and $\lambda>0$, with the conditions
\eqref{eq:pbcb1} at the passive disc and with the
state $X=(\eta_x,v)$, and let $\lambda_1\ge\lambda$ be different from
$\sigma^{\rm r}-\sigma$ for all eigenvalues $\sigma$ of $\mathcal{A}_0$
and $\sigma^{\rm r}$ of $\mathcal{A}_{\rm r}$, which excludes countably
many values. There exist vectors
$g_1,\dots,g_N\in\mathbb{C}^2$ and a vector $d\in\mathbb{R}^2$ with
$b_n\ne0$ for all $n$ such that the feedback
\begin{subequations}
\begin{align}
\begin{pmatrix}\eta_t(0,t)\\ v(0,t)\end{pmatrix}
 &= \sum_{i=1}^{N} g_i\,\ip{X(t)}{\psi_i^0} + d\,\ip{X(t)}{k},
\label{eq:blaw}\\
k &= \sum_{n\in\Z}\overline{\left(\frac{\kappa_n}{b_n}\right)}\,\psi_n,
\label{eq:bk}
\end{align}
\end{subequations}
gives a closed-loop operator that generates a strongly continuous
semigroup on $H$, and every solution satisfies
\begin{equation}
\|X(t)\| \le M e^{-\lambda t}\|X(0)\|, \qquad t\ge0,
\label{eq:bdecay}
\end{equation}
with a constant $M$ independent of $X(0)$. For real $\eta$ and $v$
the right side of \eqref{eq:blaw} is real, and the series
\eqref{eq:bk} converges in $H$. In \eqref{eq:blaw}, \eqref{eq:bk},
$\psi_i^0$, $g_i$, $\sigma_n$, $\psi_n=(p_n,q_n)$, $\kappa_n$, $b_n$
are those of Theorem~\ref{thm:inviscid} for the operators of the
bridge, with $r_n=0$ in \eqref{eq:pbn}; both finite sets of eigenvalues
contain the eigenvalue zero, which has two independent eigenvectors
for both operators.
\end{theorem}

Remark~\ref{rem:target} holds for the bridge with
\eqref{eq:pt-bc3}, \eqref{eq:pt-bc4} replaced by
$\check\eta(L,t)=\check v(L,t)=0$, with \eqref{eq:pt-bc2} replaced by
$\check v_x(0,t)=0$, and without the last term of \eqref{eq:V}. The
recipe of the previous subsection applies.

The low-mode feedback of the bridge is explicit. Zero is an eigenvalue
of $\mathcal{A}_0$ and of $\mathcal{A}_{\rm r}$ with two independent
eigenvectors, at every length. When zero has no further root vectors
and the other eigenvalues of $\mathcal{A}_0$ are simple, which holds
for $L=8\,R_0$ by computation, the two sets consist of the eigenvalue
zero, $A_N=A_N^{\rm r}=0$, and the feedback
\begin{equation}
K_0X = -\lambda_1\begin{pmatrix} \eta(0,t)\\[2pt]
 \dfrac{2}{R_0}\displaystyle\int_0^L\eta(x,t)\,dx\end{pmatrix}
\label{eq:K0bridge}
\end{equation}
gives $A_N+B_N\hat K_0=-\lambda_1I$: it shifts the double eigenvalue
zero to $-\lambda_1$, keeps its two eigenvectors, and leaves the other
eigenvalues in place. Its first row returns the radius at the disc to
$R_0$, and its second row removes the excess volume of the bridge
through the disc.

\subsection{Viscous liquid: finitely many eigenvalues moved}

\begin{theorem}[Two boundary inputs assign any decay rate to viscous jet and bridge by finite-rank feedback]\label{thm:viscous}
Let $\nu>0$, $U\ge0$, $L>0$, and $\lambda>0$. The operator
$\mathcal{A}_0$ has
finitely many eigenvalues with real part not smaller than $-\lambda$.
Let $z\in\mathbb{C}^N$ be the coordinates of the state \eqref{eq:X} in
the spectral subspace of those eigenvalues, with $\dot z = A_Nz + B_N(\eta_t(0,t),v(0,t))^{\!\top}$. The pair $(A_N,B_N)$ is controllable. For every
real matrix $K$ such that the eigenvalues of $A_N+B_NK$ have real parts
smaller than $-\lambda$, the feedback
\begin{equation}
\begin{pmatrix}\eta_t(0,t)\\ v(0,t)\end{pmatrix} = K z(t) \label{eq:law-visc}
\end{equation}
gives, for every $X(0)\in H$, a unique solution, and
\begin{equation}
\|X(t)\| \le M e^{-\lambda t}\|X(0)\|, \qquad t\ge0,
\label{eq:decay-visc}
\end{equation}
where $M$ is independent of $X(0)$.
\end{theorem}

\begin{remark}[Gain with least control effort]
Let $A_N$ collect the eigenvalues of real part larger than $-\lambda$,
and let $R$ be a positive definite $2\times2$ matrix. The gain
\begin{equation}
\begin{gathered}
K = -R^{-1}B_N^{\!\top}W^{-1}, \\
(A_N+\lambda I)W + W(A_N+\lambda I)^{\!\top} = B_NR^{-1}B_N^{\!\top},
\end{gathered}
\label{eq:least}
\end{equation}
written in real coordinates, moves each of those eigenvalues $\sigma$ to
$-2\lambda-\bar\sigma$ and leaves the other eigenvalues in place. The
simulations of Section~\ref{sec:sim} use \eqref{eq:least}.
\end{remark}

\subsection{Gain functions}

The feedback \eqref{eq:plaw}, and likewise \eqref{eq:law-visc}, is
\begin{equation}
\begin{pmatrix}\eta_t(0,t)\\ v(0,t)\end{pmatrix}
 = \int_0^LG(x)\begin{pmatrix}\eta_x(x,t)\\ v(x,t)\end{pmatrix}dx
 + g\,\eta(0,t), \label{eq:phys}
\end{equation}
with a real $2\times2$ gain function $G$, square integrable, and a real
vector $g$. The transformation \eqref{eq:pT} acts on the same three
quantities, $\eta_x$, $v$, and $\eta(0,t)$, through the inner products
$\ip{X}{\psi_n}$ and $\ip{X}{\psi_i^0}$, and its kernel is the series
\eqref{eq:pT}--\eqref{eq:prm}.

\section{Spectral properties}

The kernel of a Volterra transformation is the solution of a kernel
equation. The kernel of the transformation \eqref{eq:pT} is a series
in the eigenvectors of the jet operator, of its adjoint, and of the
operator without the pressure term, and this
section gives the four spectral facts that the series uses. The
first is how the inputs enter a mode. For an adjoint eigenvector
$\psi=(p,q)$, integration by parts in $\frac{d}{dt}\ip{X}{\psi}$ leaves
boundary terms in which the two inputs are multiplied by $p(0)$ and
$p'(0)$ (Lemma~\ref{lem:green}); for a heat equation with a Dirichlet
input the same computation gives the derivative of the eigenfunction
at the boundary. The second is that no mode has both of these
coefficients zero (Lemmas~\ref{lem:zero}, \ref{lem:pair}). The third
is that the eigenvectors form a Riesz basis and that the eigenvalues
are near $\pm j(\pi n/L)^2$ (Lemma~\ref{lem:high}). Without a Riesz
basis, the location of the eigenvalues gives no decay estimate. The
fourth is that the operator without the pressure term has the same
properties, with eigenvalues at bounded distances from those of the
jet (item 4 of Lemma~\ref{lem:high}). The
quadratic growth is that of the Euler--Bernoulli beam, which the model
becomes at high wavenumbers because of the fourth derivative
contributed by the axial curvature. The distances between the
eigenvalues then grow like $n$, whereas the eigenvalues of a
hyperbolic system are at bounded distances, and the boundedness of the
Fredholm transformation depends on this growth.

Throughout, $\psi=(p,q)$ denotes an eigenvector of $A^*$ restricted to
the components $(e,w)$.

\begin{lemma}[Green identity]\label{lem:green}
For $X\in D(A_{\rm m})$ and $\psi=(p,q)\in H^2(0,L)^2$ with
\begin{equation}
q(0)=q'(0)=0 \label{eq:adj0}
\end{equation}
and with $q'(L)=-Up(L)$, $p'(L)=Uq(L)+\mu q'(L)$ for the jet,
$q(L)=q'(L)=0$ for the bridge,
\begin{align}
\ip{A_{\rm m}(e,w)}{\psi} ={}& \ip{(e,w)}{A^*\psi} \nonumber\\
 &- \overline{p(0)}\,(\Gamma X)_1 - \overline{p'(0)}\,(\Gamma X)_2 ,
\label{eq:green}
\end{align}
where
\begin{equation}
A^*\begin{pmatrix}p\\q\end{pmatrix}
 = \begin{pmatrix} Up' + q + q''\\ -p'' + Uq' + \mu q''\end{pmatrix}.
\label{eq:adjoint}
\end{equation}
\end{lemma}

\begin{proof}
Two integrations by parts in each term of $\ip{A_{\rm m}(e,w)}{\psi}$
give the interior terms of \eqref{eq:green}. The boundary terms at
$x=L$ are $e(L)\overline{(-Up-q')(L)} +
w(L)\overline{(p'-Uq-\mu q')(L)}$ for the jet and vanish under the
stated conditions; for the bridge they are $e'(L)\overline{q(L)} -
e(L)\overline{q'(L)}$ and vanish as well. The boundary terms at $x=0$
are $-\overline{p(0)}\,(-w'-Ue)(0) - \overline{p'(0)}\,w(0)$ plus terms
multiplied by $\overline{q(0)}$ and $\overline{q'(0)}$.
\end{proof}

\begin{lemma}[Zero is not an eigenvalue of jet]\label{lem:zero}
For $U>0$ and $\mu\ge0$, zero is not an eigenvalue of $A$ restricted to
the components $(e,w)$.
\end{lemma}

\begin{proof}
A steady solution has $Ue+w'$ constant by \eqref{eq:e}, and the
constant is zero by \eqref{eq:bc2}. Substitution of $w'=-Ue$ in
\eqref{eq:w} gives $e''-\mu Ue'+(1+U^2)e=0$. By \eqref{eq:bc3},
\eqref{eq:bc4}, $e(L)=e'(L)=0$, hence $e=0$, and then $w=0$ by
\eqref{eq:bc1}.
\end{proof}

\begin{lemma}[Every mode is reachable by two inputs]\label{lem:pair}
For $U\ge0$ and $\mu\ge0$, no eigenvector $\psi=(p,q)$ of $A^*$ has
$p(0)=p'(0)=0$.
\end{lemma}

\begin{proof}
With \eqref{eq:adj0}, the vector $(p,p',q,q')$ vanishes at $x=0$. The
equation $A^*\psi=\bar\sigma\psi$ with \eqref{eq:adjoint} is a linear
system of ordinary differential equations that can be solved for
$(p'',q'')$, so $\psi=0$.
\end{proof}

\begin{lemma}[High modes of inviscid jet and bridge]\label{lem:high}
Let $\mu=0$.
\begin{enumerate}
\item The operator $A$ has compact resolvent. All but finitely many of
its eigenvalues are simple. Its root vectors form a Riesz basis of the
space of the components $(e,w)$.
\item There is $N$ such that the eigenvalues of large modulus are
$\{\sigma_n\}_{|n|>N}$, with $\sigma_{-n}=\bar\sigma_n$ and
\begin{equation}
\Big|\,\sigma_n - j\Big(\frac{\pi(n+\theta)}{L}\Big)^2\Big| \le C
\quad\text{for } n>N,
\label{eq:asym}
\end{equation}
where $\theta=-\frac14$ for the jet and $\theta=\frac12$ for the bridge.
\item For the eigenvectors $\psi_n=(p_n,q_n)$ of $A^*$ biorthogonal to
normalized eigenvectors of $A$, there are constants $0<c_1<c_2$ with
\begin{equation}
c_1|n| \le |p_n'(0)| \le c_2|n|, \qquad |p_n(0)| \le c_2,
\label{eq:pn}
\end{equation}
for $|n|>N$.
\item Let $A_{\rm r}=A-C_0$ with $C_0(e,w,a)=(0,e,0)$. The root vectors
of $A_{\rm r}$ form a Riesz basis. Its eigenvalues of large modulus are
$\{\sigma_n^{\rm r}\}_{|n|>N}$, they are simple, and
$|\sigma_n-\sigma_n^{\rm r}|\le C$. The remaining eigenvalues of $A$ and
of $A_{\rm r}$ have the same total algebraic multiplicity. For the jet
with $U>0$, every eigenvalue of $A_{\rm r}$ has one independent
eigenvector. For the bridge, the eigenvalue zero of $A_{\rm r}$ has two
independent eigenvectors, and its other eigenvalues are simple.
\end{enumerate}
\end{lemma}

The proof is in the appendix.

\section{Proof of Theorems~\ref{thm:inviscid} and \ref{thm:bridge} (inviscid)}\label{sec:proof-inviscid}

The proof has the three elements of backstepping: a target system, a
transformation, and a feedback. The target is the open-loop jet
without the pressure term, with the term $-\lambda_1X$ added and with
zero inputs. The equation that
the transformation $\check T$ must satisfy,
$\check TA_{\rm cl}=(A_{\rm r}-\lambda_1)\check T$ with the closed-loop
operator $A_{\rm cl}$, takes the place of the kernel equation. In the
coordinates $x_n=\ip{X}{\psi_n}$, a simple eigenvalue gives the scalar
system $\dot x_n=\sigma_nx_n+b_ns$ with one input $s$, and a feedback
$s=\sum_nk_nx_n$ is sought that changes every such eigenvalue to
$\nu_n=\sigma_n^{\rm r}-\lambda_1$, an eigenvalue of the target. If the
modes did not interact, $k_n=-(\sigma_n-\nu_n)/b_n$ would suffice; the
products in \eqref{eq:pkappa}
are the correction for the interaction, and they tend to one as
$n\to\infty$. Two requirements have no counterpart in Volterra
backstepping. A feedback through one scalar input gives each
eigenvalue of the closed loop one independent eigenvector and acts on
simple eigenvalues only. The low-mode feedback $K_0$ therefore handles,
with both inputs, the finitely many eigenvalues of the open loop and of
the target that are not simple (Lemma~\ref{lem:prestab}), and the gain
$k$ does not contain those modes. And the transformation is not
triangular, so its invertibility has to be proved
(Proposition~\ref{prop:fredholm}). The gain $k$ is an element of $H$
because $|b_n|$ grows like $n$, which holds for the speed input and
not for the radius input. The target has homogeneous boundary
conditions and no pressure term, and the derivative of its norm is
$-2\lambda_1$ times the norm plus nonpositive boundary terms
(Lemma~\ref{lem:energy}).

Under the scaling of Section~2, with the state \eqref{eq:Xs}, $u=(u_1,u_2)^{\!\top}$,
and $L$, $\lambda$, $\lambda_1$ the scaled length and rates,
Theorems~\ref{thm:inviscid} and \ref{thm:bridge}, with
Remark~\ref{rem:target}, state the following. The feedback is
\eqref{eq:plaw}, \eqref{eq:pk} with $u$ on the left, the decay
estimate is \eqref{eq:pdecay}, the transformation is \eqref{eq:pT},
and the target system for $\check X=(\check e,\check w,\check a)$ is
\begin{subequations}
\begin{align}
\check e_t + U\check e_x &= -\check w_{xx} - \lambda_1\check e,
\label{eq:ce}\\
\check w_t + U\check w_x &= \check e_{xx} - \lambda_1\check w,
\label{eq:cw}\\
\dot{\check a} &= - \lambda_1\check a, \label{eq:ca}
\end{align}
\end{subequations}
with $\check w(0,t)=0$, $\check w_x(0,t)+U\check e(0,t)=0$,
$\check w_x(L,t)=0$, and $\check e_x(L,t)=0$, where, for the bridge,
\eqref{eq:ca} is absent and the conditions at $x=L$ are
$\check w(L,t)=\check w_x(L,t)=0$. This is the system
$\dot{\check X}=(A_{\rm r}-\lambda_1)\check X$. The
eigenvalues $\sigma_n$, $n\in\Z$, and the eigenvectors $\psi_n$ are
those of $A_{K_0}$ and $A_{K_0}^*$, and the coefficients $b_n$ are
defined by
\begin{equation}
\frac{d}{dt}\ip{X}{\psi_n} = \sigma_n\ip{X}{\psi_n} + b_n s(t)
\label{eq:modal}
\end{equation}
for $(u_1,u_2)^{\!\top} = K_0X + d\,s$. Each $\psi_n=(p_n,q_n,r_n)$
is a finite combination of root vectors of $A^*$ and of the vector
$(0,0,1)$, by the proof of Lemma~\ref{lem:prestab}, so
\eqref{eq:green} and $\dot a=u_1$ give \eqref{eq:pbn}, which in the
scaled variables has $R_0=1$ and $d_2$ in place of $d_2/2$. The numbers
$\kappa_n$ and $\pi_m$ are \eqref{eq:pkappa} and \eqref{eq:ppi},
$A_{\rm r}$ is the scaled form of $\mathcal{A}_{\rm r}$, and the claim
\eqref{eq:Vdecay} is $\|\check X(t)\|\le e^{-\lambda_1
t}\|\check X(0)\|$. The numbers $\rho_{mn}$ and $\pi_m$ are the same in
scaled and in physical variables. The proof is given in the scaled
variables.

\begin{lemma}[Low modes shifted by two inputs]\label{lem:prestab}
Let $\mu=0$ and $U\ge0$. Let $z$ be the coordinates of $X$ in the
spectral subspace of a finite set of eigenvalues of $A$, closed under
conjugation, that contains every eigenvalue that is not simple, with
$\dot z=A_Nz+B_Nu$. Let $\sigma_n$, $n\in\Z$, be the remaining
eigenvalues, where $\Z$ consists of the integers of large modulus of
item 2 of Lemma~\ref{lem:high} and of finitely many labels. Let
$A_N^{\rm r}$ be the matrix of $A_{\rm r}$ on the root subspace of a
finite set of its eigenvalues, closed under conjugation, of the total
multiplicity $N$ of the first set, that contains every eigenvalue that
is not simple, and let $\sigma_n^{\rm r}$, $n\in\Z$, be the remaining
eigenvalues of $A_{\rm r}$, indexed so that
$|\sigma_n-\sigma_n^{\rm r}|\le C$; such sets and such an indexing
exist by item 4 of Lemma~\ref{lem:high}.
\begin{enumerate}
\item The pair $(A_N,B_N)$ is controllable.
\item For every real $\lambda_1$ there is a real $\hat K_0$ such that
$\tilde A_N=A_N+B_N\hat K_0$ is similar to $A_N^{\rm r}-\lambda_1I$.
\item For every $K_0=\hat K_0z$ such that no eigenvalue of
$\tilde A_N$ is in $\{\sigma_n\}_{n\in\Z}$, the operator $A_{K_0}$ is
similar to the direct sum of $\tilde A_N$ and the diagonal operator with
the entries $\sigma_n$, $n\in\Z$, and each $\sigma_n$ is a simple
eigenvalue of $A_{K_0}$.
\item For every $d\in\mathbb{R}^2$ with $d_2\ne0$, outside a countable
set of directions, the coefficients $b_n$ in \eqref{eq:modal} satisfy
$b_n\ne0$ for all $n\in\Z$ and $c|n|\le|b_n|\le C|n|$ for large $|n|$.
\end{enumerate}
\end{lemma}

\begin{proof}
\emph{Item 1.} By \eqref{eq:green}, a left eigenvector of $A_N$ is an
eigenvector $\psi$ of $A^*$, with the row $(-\overline{p(0)},
-\overline{p'(0)})$ of input coefficients, or, for $U>0$, the
coordinate $a$ with the row $(1,0)$. The row of $\psi$ is nonzero by
Lemma~\ref{lem:pair}. For $U>0$ the eigenvalue zero of $a$ is not an
eigenvalue of the remaining block by Lemma~\ref{lem:zero}, so no left
eigenvector of the augmented block has a zero row. The Hautus test
gives controllability.

\emph{Item 2.} By Rosenbrock's theorem \cite{rosenbrock}, a controllable
pair with the controllability indices $k_1\ge k_2$ admits a real
feedback matrix that gives the closed-loop matrix the prescribed
invariant polynomials $\psi_1$, $\psi_2$, with $\psi_2$ a divisor of
$\psi_1$ and $\deg\psi_1+\deg\psi_2=N$, if and only if
$\deg\psi_1\ge k_1$. Two matrices with the same invariant polynomials
are similar. For the jet every eigenvalue of $A_N^{\rm r}$ has one
independent eigenvector, by item 4 of Lemma~\ref{lem:high}, so
$\psi_2=1$ and $\deg\psi_1=N$. For the bridge
$\psi_2(s)=s+\lambda_1$ and $\deg\psi_1=N-1$, and $k_1\le N-1$
because $B_N$ has rank two: the eigenvalue zero of $A$ has the adjoint
eigenvectors $(p,q)=(\alpha+\beta x,0)$, whose rows
$(-\bar\alpha,-\bar\beta)$ of input coefficients are independent.

\emph{Item 3.} Let $x_n=\ip{X}{\psi_n}$, $n\in\Z$, with $\psi_n$ the
eigenvector of $A^*$ for $\bar\sigma_n$. By
\eqref{eq:green}, along $\Gamma X = \hat K_0z$,
\begin{subequations}
\begin{align}
\dot z &= \tilde A_Nz, \label{eq:low}\\
\dot x_n &= \sigma_nx_n + \beta_n\hat K_0z, \qquad
\beta_n = \big(-\overline{p_n(0)},\,-\overline{p_n'(0)}\big),
\label{eq:highmodes}
\end{align}
\end{subequations}
with $\beta_n=(1,0)$ for the coordinate $a$.
The rows $y_n = \beta_n\hat K_0(\tilde A_N-\sigma_n)^{-1}$ satisfy
$|y_n|\le C/|n|$, by \eqref{eq:pn} and $|\sigma_n|\ge cn^2$. The rows are
square summable, so the map $(z,x)\mapsto(z,(x_n-y_nz)_n)$ is bounded
with bounded inverse, and it brings \eqref{eq:low},
\eqref{eq:highmodes} to diagonal form in the coordinates $x$. Let
$\mathcal{B}$ be the operator defined by \eqref{eq:low},
\eqref{eq:highmodes} on its maximal domain; it is similar to the
direct sum of $\tilde A_N$ and the diagonal operator with entries
$\sigma_n$, $n\in\Z$, and $A_{K_0}\subset\mathcal{B}$ in the coordinates
$(z,x)$. Let $s$ be in the resolvent sets of $A$ and $\mathcal{B}$, and
let $D_s^0c$ solve $(s-A_{\rm m})D_s^0c=Ec$, $\Gamma D_s^0c=c$, for
$c\in\mathbb{C}^2$. The coordinates $z$ of $D_s^0c$ are
$(s-A_N)^{-1}B_Nc$, and
$\det\big(I-\hat K_0(s-A_N)^{-1}B_N\big)
=\det(s-\tilde A_N)/\det(s-A_N)\ne0$. Hence, for $f\in H$, there is
$c$ such that $X=(s-A)^{-1}f+D_s^0c$ satisfies $\Gamma X=K_0X$, so
$s-A_{K_0}$ is onto and $A_{K_0}=\mathcal{B}$.

\emph{Item 4.} With $u = \hat K_0z+ds$, the coordinate $x_n-y_nz$,
which is $\ip{X}{\psi_n}$ for the eigenvector $\psi_n$ of $A_{K_0}^*$,
has the input coefficient
\begin{equation}
b_n = \beta_n\big[I + \hat K_0(\sigma_n-\tilde A_N)^{-1}B_N\big]d
 = -\overline{p_n'(0)}\,d_2 + O(1).
\label{eq:bn}
\end{equation}
The row $\beta_n$ is nonzero by Lemma~\ref{lem:pair}, and the bracket
in \eqref{eq:bn} is invertible, with the determinant
$\det(\sigma_n-A_N)/\det(\sigma_n-\tilde A_N)$; each row annihilates
at most one real direction, so at most countably many directions are
excluded.
For $d$ outside that set, \eqref{eq:pn} gives
$c|n|\le|b_n|\le C|n|$ for large $|n|$.
\end{proof}

\begin{proposition}[Fredholm transformation to assigned simple eigenvalues]\label{prop:fredholm}
Let $J$ be the union of $\{n\in\mathbb{Z}:|n|>N\}$ and a finite set of
labels, for which $|n|$ is read as $1$. Let $\{\sigma_n\}_{n\in\Z}$,
$\{\nu_n\}_{n\in\Z}$, and
$\{b_n\}_{n\in\Z}$ be complex numbers and $\theta$ real,
such that the $\nu_n$ are distinct, $\nu_m\ne\sigma_n$ for all $n$, $m$,
and, for constants $0<c<C$ and all $n\ne m$ in $J$,
\begin{subequations}
\begin{align}
|\sigma_n-\sigma_m| &\ge c\,|n-m|\,(|n|+|m|), \label{eq:gap}\\
|\sigma_n-\nu_m| &\ge c\,|n-m|\,(|n|+|m|), \label{eq:gap2}\\
c|n| &\le |b_n| \le C|n|, \label{eq:bsize}\\
\big|\,|\sigma_n| - \big(\pi(|n|+\theta)/L\big)^2\big| &\le C, \nonumber\\
|\mathrm{Re}\,\sigma_n| \le C, \qquad |\sigma_n-\nu_n| &\le C, \label{eq:size}
\end{align}
\end{subequations}
where $|n-m|$ is read as $1$ when $n$ or $m$ is one of the finitely
many labels.
Let $\kappa_n$ be given by \eqref{eq:pkappa}, $k_n=\kappa_n/b_n$, and
\begin{equation}
S_{nm} = \frac{(\sigma_m-\nu_m)\,b_n}{b_m\,(\sigma_n-\nu_m)},
\qquad n,m\in J. \label{eq:S}
\end{equation}
Then:
\begin{enumerate}
\item the products \eqref{eq:pkappa} converge, $\sup_n|\kappa_n|<\infty$,
and $(k_n)\in\ell^2$;
\item for every $m$,
\begin{equation}
\sum_{n\in\Z}\frac{\kappa_n}{\nu_m-\sigma_n} = 1;
\label{eq:identity}
\end{equation}
\item $S-I$ is a Hilbert--Schmidt operator on $\ell^2(\Z)$, and $S$ is
invertible;
\item the operator $(\mathcal{A}x)_n = \sigma_nx_n +
b_n\sum_kk_kx_k$, on the domain of all $x\in\ell^2$ for which
$\mathcal{A}x\in\ell^2$, satisfies
\begin{equation}
\mathcal{A} = S\,\mathrm{diag}(\nu_m)\,S^{-1};
\label{eq:similar}
\end{equation}
\item with $\pi_m$ given by \eqref{eq:ppi},
\begin{equation}
\big(S^{-1}\big)_{mn} = \frac{\pi_m\,\kappa_n\,b_m}
{b_n\,(\nu_m-\sigma_n)}. \label{eq:Sinv}
\end{equation}
\end{enumerate}
\end{proposition}

\begin{proof}
\emph{Item 1.} The factors of \eqref{eq:pkappa} are
$1+(\sigma_k-\nu_k)/(\sigma_n-\sigma_k)$. By \eqref{eq:gap} and
\eqref{eq:size},
\begin{align}
\sum_{k\ne n}\frac{|\sigma_k-\nu_k|}{|\sigma_n-\sigma_k|}
 &\le C\sum_{k\ne n}\frac{1}{|n-k|\,(|n|+|k|)} \nonumber\\
 &\le \frac{C\ln(2+|n|)}{|n|}. \label{eq:sumgap}
\end{align}
The products
converge, are bounded, and no factor vanishes because
$\nu_k\ne\sigma_n$. By
\eqref{eq:bsize}, $|k_n|\le C/|n|$.

\emph{Item 2.} Let
\begin{equation}
\begin{aligned}
F(s) &= \prod_{k\in\Z}\frac{s-\nu_k}{s-\sigma_k}, \\
G(s) &= F(s) - 1 + \sum_{n\in\Z}\frac{\kappa_n}{s-\sigma_n}.
\end{aligned}
\label{eq:F}
\end{equation}
The function $F$ is meromorphic with simple poles at $\sigma_n$ and
residues $-\kappa_n$, so $G$ is entire. By \eqref{eq:size} there are
radii $r_i\to\infty$ with $|s-\sigma_k|\ge c(1+|i-|k||)(i+|k|)$ on
$|s|=r_i$. On these circles $\sum_k1/|s-\sigma_k|\le C\ln i/i$, hence
$F\to1$ and the sum in \eqref{eq:F} tends to zero, uniformly. By the
maximum principle $G=0$. The zeros of $F$ are
$\nu_m$, which gives \eqref{eq:identity}.

\emph{Item 3.} $S_{mm}=1$. For $n\ne m$, by \eqref{eq:gap2},
\eqref{eq:bsize}, \eqref{eq:size},
\begin{equation}
|S_{nm}|\le \frac{C|n|}{|m|\,|n-m|\,(|n|+|m|)}, \label{eq:Snm}
\end{equation}
and $\sum_{n\ne m}|S_{nm}|^2\le C/m^2$. Hence $S-I$ is Hilbert--Schmidt and
$S$ is Fredholm of index zero. Let $y\in\ell^2$ with $S^*y=0$, and let
$h(s)=\sum_nb_n\bar y_n/(s-\sigma_n)$. Then $h(\nu_m)=0$
for all $m$, and the zeros $\nu_m$ of $F$ are simple, so $h/F$ is
entire. On the circles $|s|=r_i$,
$|h(s)|^2\le\|y\|^2\sum_n|b_n|^2/|s-\sigma_n|^2\le C\|y\|^2$, and
$F\to1$, so $h/F$ is bounded, hence constant. Along the negative real
axis $h(s)\to0$ and $F(s)\to1$. Hence $h=0$, its residues $b_n\bar
y_n$ vanish, and $y=0$. The operator $S$ is therefore onto, and
invertible.

\emph{Item 4.} Let $s_m$ be column $m$ of $S$. By \eqref{eq:identity},
\begin{align}
\sigma_n(s_m)_n + b_n\sum_kk_k(s_m)_k
 &= \sigma_n(s_m)_n - \frac{(\sigma_m-\nu_m)b_n}{b_m} \nonumber\\
 &= \nu_m(s_m)_n. \label{eq:eig}
\end{align}
The operator $\mathcal{A}$ is closed, so it extends the operator
$\mathcal{R}=S\,\mathrm{diag}(\nu_m)S^{-1}$. Let $s$ be a number
outside $\{\sigma_n\}\cup\{\nu_m\}$. If
$\mathcal{A}x=sx$, then $x_n=b_n\gamma/(s-\sigma_n)$ with
$\gamma=\sum_kk_kx_k$, and $\gamma=\gamma\,(1-F(s))$, so $x=0$. Since
$s-\mathcal{R}$ is onto and $s-\mathcal{A}$ is one to one,
$\mathcal{A}=\mathcal{R}$.

\emph{Item 5.} Let $W_{mn}$ be the
right side of \eqref{eq:Sinv}. Differentiation of $G=0$ in
\eqref{eq:F} gives $F'(\nu_m)=\sum_n\kappa_n/(\nu_m-\sigma_n)^2$, and
the product in \eqref{eq:F} gives
$\pi_m=-1/\big((\sigma_m-\nu_m)F'(\nu_m)\big)$. For
$m\ne k$, partial fractions and \eqref{eq:identity} give
\begin{align}
\sum_nW_{mn}S_{nk} ={}& \frac{(\sigma_k-\nu_k)\pi_mb_m}{b_k(\nu_m-\nu_k)} \nonumber\\
&\times\sum_n\kappa_n\Big[\frac{1}{\nu_m-\sigma_n}-\frac{1}{\nu_k-\sigma_n}\Big]
 = 0, \label{eq:WS}
\end{align}
and $\sum_nW_{mn}S_{nm}=-(\sigma_m-\nu_m)\pi_mF'(\nu_m)=1$. Hence $WS=I$,
and $W=S^{-1}$ by item 3.
\end{proof}

\begin{lemma}[Energy identity without pressure term]\label{lem:energy}
For $\mu=0$, $U\ge0$, $X\in D(A)$, and $A_{\rm r}=A-C_0$ with
$C_0(e,w,a)=(0,e,0)$,
\begin{subequations}
\begin{align}
2\,\mathrm{Re}\,\ip{A_{\rm r}X}{X}
 &= -U\big(|e(L)|^2+|w(L)|^2+|e(0)|^2\big), \label{eq:energy-r}\\
\mathrm{Re}\,\ip{AX}{X} &\le \tfrac12\|X\|^2, \label{eq:energy}
\end{align}
\end{subequations}
where the right side of \eqref{eq:energy-r} is zero for the bridge.
\end{lemma}

\begin{proof}
Integration by parts with $w(0)=0$, $w'(0)=-Ue(0)$, and the conditions
at $x=L$ gives
\begin{align}
2\,\mathrm{Re}\,\ip{AX}{X} ={}& -U\big(|e(L)|^2+|w(L)|^2\big) - U|e(0)|^2
 \nonumber\\
 &+ 2\,\mathrm{Re}\int_0^Le\,\bar w\,dx \label{eq:energy2}
\end{align}
for the jet: the terms $-w''\bar e$ and $e''\bar w$ cancel up to
boundary terms. For the bridge the boundary terms vanish. The last term is $2\,\mathrm{Re}\,\ip{C_0X}{X}$; it is at most $\|X\|^2$, and it is absent for $A_{\rm r}$.
\end{proof}

\begin{proof}[Proof of Theorems~\ref{thm:inviscid} and \ref{thm:bridge} and of Remark~\ref{rem:target}]
\emph{Step 1.} Let the finite sets of eigenvalues, $z$, $\Z$,
$A_N^{\rm r}$, and $\sigma_n^{\rm r}$ be as in Lemma~\ref{lem:prestab},
and let $\lambda_1\ge\lambda$ be different from $\sigma^{\rm r}-\sigma$
for all eigenvalues $\sigma$ of $A$ and $\sigma^{\rm r}$ of
$A_{\rm r}$. Let $\nu_n=\sigma_n^{\rm r}-\lambda_1$. Then the $\nu_n$
are distinct and $\nu_m\ne\sigma_n$ for all $n$, $m$.
Choose $\hat K_0$ by item 2 of Lemma~\ref{lem:prestab}. The
eigenvalues of $\tilde A_N$ are those of $A_N^{\rm r}$ shifted by
$\lambda_1$; none of them is in $\{\sigma_n\}_{n\in\Z}$ or in
$\{\nu_n\}_{n\in\Z}$. Choose $d$ by item 4 of
Lemma~\ref{lem:prestab}.

\emph{Step 2.} The estimate \eqref{eq:asym} gives \eqref{eq:gap} and
the first two parts of \eqref{eq:size}, and item 4 of
Lemma~\ref{lem:high} gives the third. For large $|n|$, $|m|$,
\eqref{eq:gap2} holds because
$|\sigma_n-\nu_m|\ge|\mathrm{Im}(\sigma_n-\sigma_m^{\rm r})|$, and
the remaining pairs are covered by step 1. Item 4 of
Lemma~\ref{lem:prestab} gives \eqref{eq:bsize}.

\emph{Step 3.} Let $\Pi X=\big(z,(\ip{X}{\psi_n})_{n\in\Z}\big)$, an
isomorphism of $H$ onto $\mathbb{C}^N\oplus\ell^2(\Z)$ by item 1 of
Lemma~\ref{lem:high} and item 3 of Lemma~\ref{lem:prestab}. By item 1 of
Proposition~\ref{prop:fredholm}, $k=\sum_n\bar k_n\psi_n$ converges in
$H$ and $\ip{X}{k}=\sum_nk_nx_n$. The function $k$ is real because the
data are closed under conjugation.

\emph{Step 4.} Let $A_{\rm cl}$ be the closed-loop operator, with the
boundary condition $\Gamma X = K_0X+d\ip{X}{k}$, and let
\begin{equation}
\mathcal{C}\begin{pmatrix}z\\ x\end{pmatrix}
=\begin{pmatrix}\tilde A_Nz+B_Nd\sum_kk_kx_k\\ \mathcal{A}x\end{pmatrix}
\label{eq:Ccl}
\end{equation}
on $\mathbb{C}^N\oplus\ell^2(\Z)$, with $\mathcal{A}$ of item 4 of
Proposition~\ref{prop:fredholm}. By \eqref{eq:green},
\eqref{eq:modal}, and $\dot z=A_Nz+B_Nu$, $\Pi A_{\rm cl}X =
\mathcal{C}\,\Pi X$ for $X\in D(A_{\rm cl})$, hence
$A_{\rm cl}\subset\Pi^{-1}\mathcal{C}\,\Pi$. Let $s$ be in the
resolvent sets of $A_{K_0}$ and $\mathcal{C}$ with $F(s)\ne0$, and let
$D_s$ solve $(s-A_{\rm m})D_s=E(K_0D_s+d)$ with the boundary condition
$\Gamma D_s=K_0D_s+d$.
Then $\ip{D_s}{\psi_n}=b_n/(s-\sigma_n)$ and
$\ip{D_s}{k}=1-F(s)$. For $f\in H$, the element
$X=(s-A_{K_0})^{-1}f+\gamma D_s$ with
$\gamma=\ip{(s-A_{K_0})^{-1}f}{k}/F(s)$ is in $D(A_{\rm cl})$ and
satisfies $(s-A_{\rm cl})X=f$. Hence $s-A_{\rm cl}$ is onto, and
$A_{\rm cl}=\Pi^{-1}\mathcal{C}\,\Pi$.

\emph{Step 5.} By item 4 of Proposition~\ref{prop:fredholm} and
\eqref{eq:eig}, $\mathcal{A}=S\,\mathrm{diag}(\nu_m)S^{-1}$
and $\sum_kk_kS_{km}=-(\sigma_m-\nu_m)/b_m$. Let $\xi=S^{-1}x$, which is
\eqref{eq:pxi} by \eqref{eq:Sinv}. In the variables $(z,\xi)$ the
operator \eqref{eq:Ccl} is
\begin{equation}
\begin{pmatrix}z\\ \xi\end{pmatrix}\mapsto
\begin{pmatrix}\tilde A_Nz-B_Nd\sum_m(\sigma_m-\nu_m)\xi_m/b_m\\
\big(\nu_m\xi_m\big)_m\end{pmatrix}.
\label{eq:Ctri}
\end{equation}
The vectors $r_m$ of \eqref{eq:prm} satisfy
$(\tilde A_N-\nu_m)r_m=(\sigma_m-\nu_m)B_Nd/b_m$ and
$|r_m|\le C|m|^{-3}$, by \eqref{eq:bsize} and \eqref{eq:size}. Hence
$\zeta=z-\sum_mr_m\xi_m$ is a bounded function of $(z,\xi)$, and
\eqref{eq:Ctri} is the direct sum of $\tilde A_N$ and the diagonal
operator with entries $\nu_m$ in the variables
$(\zeta,\xi)$. With $P$ such that
$\tilde A_NP=P(A_N^{\rm r}-\lambda_1I)$, the
bounded map $\Theta(z,x)=(P^{-1}\zeta,\xi)$, which has a bounded
inverse, satisfies
$\Theta\,\mathcal{C}\,\Theta^{-1}=(A_N^{\rm r}-\lambda_1I)\oplus
\mathrm{diag}(\sigma_m^{\rm r}-\lambda_1)$. By item 4 of
Lemma~\ref{lem:high}, this operator is
$\Pi_{\rm r}(A_{\rm r}-\lambda_1I)\Pi_{\rm r}^{-1}$, where
$\Pi_{\rm r}X$ consists of the coordinates of $X$ with respect to the
root vectors of $A_{\rm r}$ for the finite set and to its eigenvectors
for $\sigma_n^{\rm r}$, $n\in\Z$. Let
$\check T=\Pi_{\rm r}^{-1}\Theta\,\Pi$, which is
\eqref{eq:pT}. Then $\check T$ is bounded with bounded inverse and
$\check TA_{\rm cl}\check T^{-1}=A_{\rm r}-\lambda_1I$, which is the
operator of the target \eqref{eq:ce}--\eqref{eq:ca}. The root vectors
of $A_{\rm r}$ form a Riesz basis and the real parts of its eigenvalues
are bounded, so $A_{\rm r}$, and with it $A_{\rm cl}$, generates a
strongly continuous semigroup.

\emph{Step 6.} For a solution with $X(0)\in D(A_{\rm cl})$,
$\check X(t)\in D(A)$, and \eqref{eq:energy-r} gives
\begin{align}
\frac{d}{dt}\|\check X\|^2
 &= 2\,\mathrm{Re}\,\ip{(A_{\rm r}-\lambda_1)\check X}{\check X} \nonumber\\
 &= -2\lambda_1\|\check X\|^2 \nonumber\\
 &\quad - U\big(|\check e(L)|^2+|\check w(L)|^2+|\check e(0)|^2\big),
 \label{eq:lyap}
\end{align}
which is \eqref{eq:Vdot}. By density,
$\|\check X(t)\|\le e^{-\lambda_1t}\|\check X(0)\|$ for all
solutions, which is \eqref{eq:Vdecay}, and \eqref{eq:pdecay} holds with
$M=\|\check T\|\,\|\check T^{-1}\|$.
\end{proof}

\section{Proof of Theorem~\ref{thm:viscous} (viscous)}

With viscosity the eigenvalues do not stay near the imaginary axis.
For $U=0$, a solution $e^{st}e^{jmx}$ of \eqref{eq:e}, \eqref{eq:w}
satisfies $s^2+\mu m^2s+m^4-m^2=0$, and the real parts of both roots
tend to $-\infty$ as $m\to\infty$. Finitely many eigenvalues lie to the
right of $-\lambda$, and the feedback has to move only those, as for a
parabolic equation. What requires proof is the decay of the infinitely
many modes that are not fed back, since the inputs enter their
equations. Two facts give it. The semigroup is analytic
(Lemma~\ref{lem:analytic}), so that on the invariant subspace of those
modes the decay rate is determined by the spectrum, with no Riesz
basis needed. And the forcing of those modes is the input and its time
derivative, which decay with the finitely many coordinates that are
fed back.

\begin{lemma}[Analytic semigroup for viscous liquid]\label{lem:analytic}
For $\mu>0$ and $U\ge0$, the operator $A$ has compact resolvent and
generates an analytic semigroup on $H$.
\end{lemma}

\begin{proof}
It suffices to show that there are $C$ and $r_0$ with
\begin{equation}
\|(s-A)^{-1}\| \le \frac{C}{|s|} \qquad\text{for } \mathrm{Re}\,s\ge0,\
|s|\ge r_0, \label{eq:res}
\end{equation}
Then $\|(s-(A-r_0))^{-1}\|\le C/|s|$ for $\mathrm{Re}\,s>0$, the
Neumann series extends this estimate to a sector
$|\arg s|<\pi/2+\delta$, and $A-r_0$ generates a bounded analytic
semigroup \cite[Theorem II.4.6]{en}. The component $a$ is not coupled to
$(e,w)$ in $A$ and is omitted.

\emph{Principal part.} With $Y=(e,w)^{\!\top}$, the principal part of
\eqref{eq:e}, \eqref{eq:w} is
\begin{equation}
Y_t = \mathcal{M}Y_{xx}, \qquad
\mathcal{M} = \begin{pmatrix}0&-1\\1&\mu\end{pmatrix}.
\label{eq:M}
\end{equation}
The eigenvalues $\rho_1$, $\rho_2$ of $\mathcal{M}$ solve
$\rho^2-\mu\rho+1=0$ and have positive real parts. Hence, for
$\mathrm{Re}\,s\ge0$ and real $\zeta$,
$\|(s+\zeta^2\mathcal{M})^{-1}\|\le C/(|s|+\zeta^2)$. For
$f\in L^2(0,L)^2$ extended by zero, the solution $Y_0$ of
$sY_0-\mathcal{M}Y_0''=f$ on the line therefore satisfies
\begin{equation}
\begin{aligned}
|s|\,\|Y_0\| + |s|^{1/2}\|Y_0'\| + \|Y_0''\| &\le C\|f\|, \\
|s|^{3/4}|Y_0(x)| + |s|^{1/4}|Y_0'(x)| &\le C\|f\|,
\end{aligned}
\label{eq:line}
\end{equation}
where the pointwise bounds follow from
$|g(x)|^2\le2\|g\|\,\|g'\|$.

\emph{Boundary conditions.} For $\mu\ne2$ the solutions of
$sY=\mathcal{M}Y''$ on $(0,L)$ are spanned by
$v_ie^{-\varkappa_ix}$ and $v_ie^{-\varkappa_i(L-x)}$, $i=1,2$, with
$v_i=(1,-\rho_i)^{\!\top}$ and $\varkappa_i=(s/\rho_i)^{1/2}$,
$\mathrm{Re}\,\varkappa_i\ge c|s|^{1/2}$. The principal boundary
conditions are $w=0$, $w'=0$ at $x=0$ and at the passive disc, and
$e'=0$, $w'=0$ at the exit of the jet. Applied to
$\alpha_1v_1e^{-\varkappa_1\xi}+\alpha_2v_2e^{-\varkappa_2\xi}$, with
$\xi$ the distance from the boundary point and with each condition of
first order divided by $s^{1/2}$, they give the matrices
\begin{equation}
\begin{pmatrix}-\rho_1&-\rho_2\\ \rho_1^{1/2}&\rho_2^{1/2}\end{pmatrix},
\qquad
\begin{pmatrix}-\rho_1^{-1/2}&-\rho_2^{-1/2}\\
\rho_1^{1/2}&\rho_2^{1/2}\end{pmatrix}, \label{eq:lop}
\end{equation}
which do not depend on $s$ and have the nonzero determinants
$(\rho_1\rho_2)^{1/2}(\rho_2^{1/2}-\rho_1^{1/2})$ and
$(\rho_1-\rho_2)(\rho_1\rho_2)^{-1/2}$. For $\mu=2$, $\rho_1=\rho_2=1$,
the decaying solutions are
$e^{-s^{1/2}\xi}\big[\alpha-\tfrac12s^{1/2}(\alpha_1+\alpha_2)\,\xi\,
(1,-1)^{\!\top}\big]$, $\alpha\in\mathbb{C}^2$; the conditions $w=w'=0$
give $\alpha_2=0$ and then $\alpha_1=0$, and the conditions $e'=w'=0$
give $\alpha_1+\alpha_2=0$ and then $\alpha_1=0$. The terms that couple
the two boundaries are of size $e^{-c|s|^{1/2}}$. Hence, for $|s|\ge r_0$,
the solution $Y_1$ of $sY_1=\mathcal{M}Y_1''$ with boundary data $g_0$
in the conditions of order zero and $g_1$ in the conditions of order
one exists, is unique, and satisfies
\begin{subequations}
\begin{align}
\|Y_1\| &\le C\big(|s|^{-1/4}|g_0| + |s|^{-3/4}|g_1|\big), \label{eq:bd1}\\
\|Y_1'\| &\le C\big(|s|^{1/4}|g_0| + |s|^{-1/4}|g_1|\big), \label{eq:bd2}\\
\max_x|Y_1(x)| &\le C\big(|g_0| + |s|^{-1/2}|g_1|\big). \label{eq:bd3}
\end{align}
\end{subequations}
With $g_0$, $g_1$ the boundary values of $-Y_0$ and \eqref{eq:line},
$Y=Y_0+Y_1$ solves the principal problem with zero boundary data and
\begin{equation}
|s|\,\|Y\| + |s|^{1/2}\|Y'\| + |s|^{3/4}\max_x|Y(x)| \le C\|f\|.
\label{eq:princ}
\end{equation}

\emph{Terms of lower order.} The equation $(s-A)Y=f$ is the principal
problem with the right side $f-UY'+(0,e)^{\!\top}$ and with the datum
$g_1=-Ue(0)$ in the condition \eqref{eq:bc2}. By \eqref{eq:bd1}--\eqref{eq:princ}, the map that sends $Y$ to the
solution of the principal problem with these data is a contraction in
the norm on the left of \eqref{eq:princ} for $|s|\ge r_0$, with
constant $C|s|^{-1/2}$. Its fixed point is the solution of $(s-A)Y=f$
and satisfies \eqref{eq:res}. The domain of $A$ is contained in
$H^2(0,L)^2$, so the resolvent is compact.
\end{proof}

\begin{proof}[Proof of Theorem~\ref{thm:viscous}]
By Lemma~\ref{lem:analytic}, the spectrum of $A$ consists of
eigenvalues of finite multiplicity, finitely many in each half-plane
$\mathrm{Re}\,s\ge-\lambda$. Let $\mathcal{P}$ be the spectral projection onto
the root vectors of those eigenvalues. Controllability of $(A_N,B_N)$
follows from Lemmas~\ref{lem:green}, \ref{lem:zero}, \ref{lem:pair} as
in item 1 of Lemma~\ref{lem:prestab}; for the bridge, the eigenvalue
zero has the adjoint eigenvectors $(p,q)=(\alpha+\beta x,0)$, whose
rows $(-\bar\alpha,-\bar\beta)$ of input coefficients are independent.

With \eqref{eq:law-visc}, $\dot z=(A_N+B_NK)z$, so $|z(t)|\le
Ce^{-\lambda' t}|z(0)|$ with some $\lambda'>\lambda$, and $u=Kz$ is
smooth with the same bound on $u$ and $\dot u$. Let $D_0$ be a smooth
map from $\mathbb{C}^2$ to $D(A_{\rm m})$ with $\Gamma D_0u=u$. The
function $Y=(I-\mathcal{P})(X-D_0u)$ satisfies
\begin{equation}
\dot Y = AY + (I-\mathcal{P})\big(A_{\rm m}D_0u - D_0\dot u\big).
\label{eq:Y}
\end{equation}
The restriction of the analytic semigroup to the range of $I-\mathcal{P}$ decays
faster than $e^{-\lambda t}$, because its generator has spectrum in
$\mathrm{Re}\,s<-\lambda$. The variation-of-constants formula for
\eqref{eq:Y}, the identity $X=\mathcal{P}X+Y+(I-\mathcal{P})D_0u$, and the bound on $z$,
which determines $\mathcal{P}X$, give \eqref{eq:decay-visc}.
\end{proof}

\section{Simulations}\label{sec:sim}

The feedback \eqref{eq:law-visc}, \eqref{eq:least} is applied to the
nonlinear model \eqref{eq:nl-mass}--\eqref{eq:nl-curv} with
$\mu=0.3$, $U=1.5\,c$, and $L=24\,R_0$, which is twelve diameters. For
water these values correspond to a jet of diameter
$5.6\,\mu\mathrm{m}$, speed $5.4\,\mathrm{m/s}$, and length
$67\,\mu\mathrm{m}$, with the time unit $R_0/c=0.78\,\mu\mathrm{s}$.
The open-loop linearization has eigenvalues with real part up to
$0.15\,c/R_0$. The feedback moves the twelve eigenvalues of real part
larger than $-0.3\,c/R_0$, and the eigenvalue of $\eta(0,t)$, with
$\lambda=0.3\,c/R_0$ and $R=\mathrm{diag}(1,0.1)$. The nozzle speed is
limited from below by zero, so the nozzle cannot draw liquid back. The
initial condition is a bump of the radius, centered three radii from
the nozzle, with the liquid at the speed $U$.

\begin{figure*}[p]
\centering
\includegraphics[height=0.93\textheight]{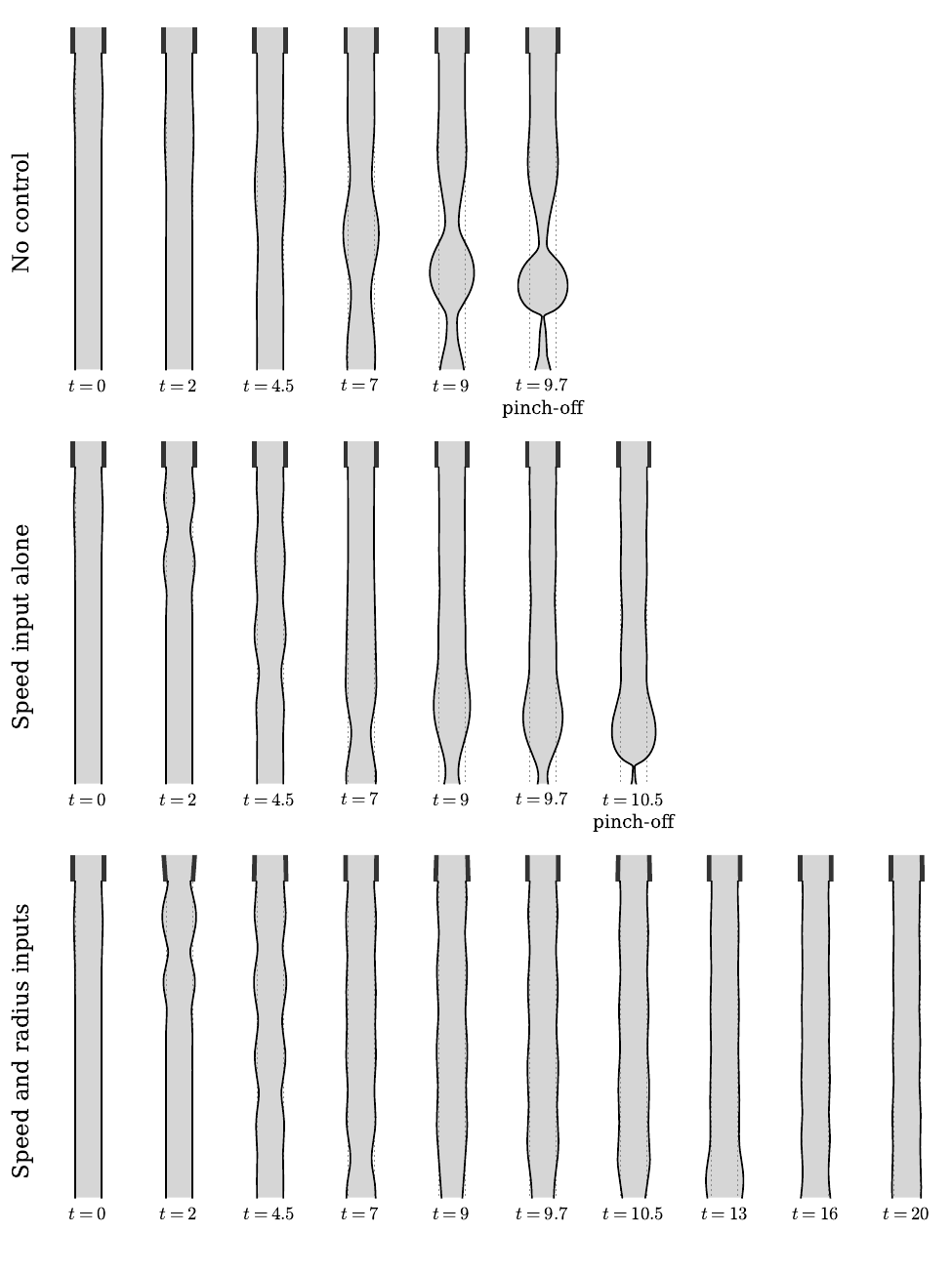}
\caption{Snapshots of the jet, drawn to scale, for the nonlinear model
with $\mu=0.3$, $U=1.5\,c$, $L=24\,R_0$, and an initial bump of $10\%$
of the radius; the liquid flows downward from the nozzle, the dashed
lines mark the radius $R_0$, $t$ is in units of $R_0/c$, and the three
rows share the times of their snapshots. Top: no control, pinch-off at
$t=9.7$. Middle: speed input alone, pinch-off delayed to $t=10.5$.
Bottom: speed and radius inputs with the feedback \eqref{eq:law-visc},
\eqref{eq:least}; the nozzle changes its radius, and the jet returns to
the uniform state.}
\label{fig:snap}
\end{figure*}

\begin{figure*}[t]
\centering
\includegraphics[width=\textwidth]{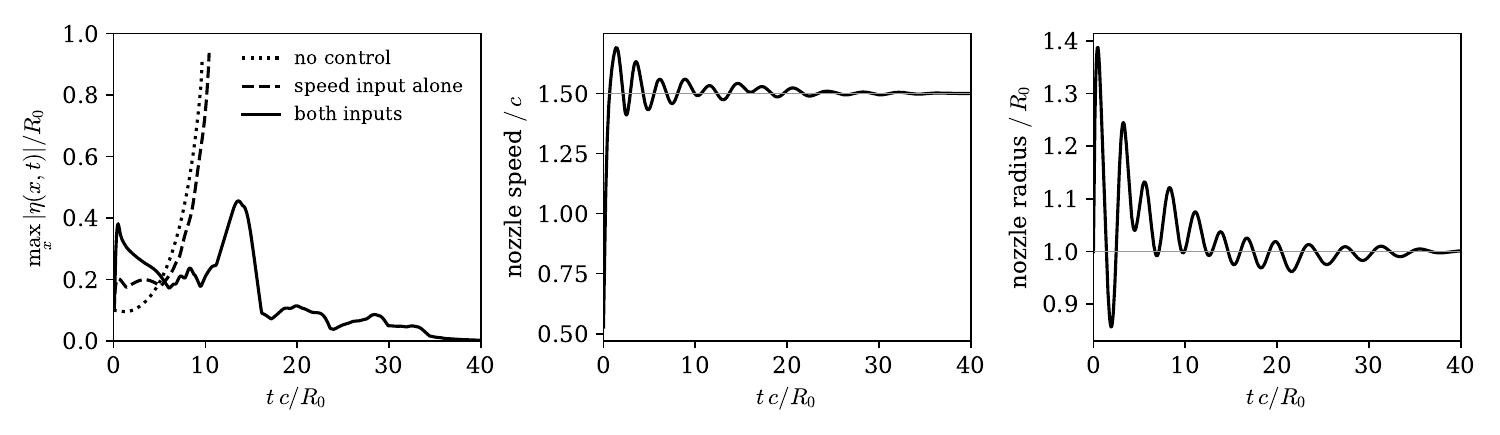}
\caption{Nonlinear model, $\mu=0.3$, $U=1.5\,c$, $L=24\,R_0$, initial
bump of $10\%$ of the radius. Left: largest deviation of the radius
along the jet; the curves of the two cases that pinch off end at the
pinch-off time. Center and right: the two nozzle commands of the
feedback \eqref{eq:law-visc}, \eqref{eq:least}.}
\label{fig:sim}
\end{figure*}

Figures~\ref{fig:snap} and \ref{fig:sim} show a bump of $10\%$ of the radius. Without
control the jet pinches off at $t=9.7\,R_0/c$. The twelve eigenvalues
are controllable through the speed input alone, by computation. With the speed input
alone, with the twelve eigenvalues moved to the real part $-0.3\,c/R_0$,
the jet pinches off at $t=10.5\,R_0/c$. With both inputs the largest
deviation of the radius is $0.46\,R_0$, the nozzle speed stays between
$0.53\,c$ and $1.69\,c$, the nozzle radius stays between $0.86\,R_0$ and
$1.39\,R_0$, and the jet returns to the uniform state. For a bump of
$5\%$ both designs keep the jet intact, with the largest deviation
$0.48\,R_0$ for the speed input alone and $0.17\,R_0$ for both inputs
with $R=\mathrm{diag}(1,1)$.

\section{Jets and bridges in technology}

\subsection{Jets}

Table~\ref{tab:tech} lists liquid jets that must stay intact over a
working length. Without control, a jet of diameter $2R_0$ from a
conventional nozzle breaks into drops at the distance
$13\,\mathrm{We}^{1/2}$ diameters from the nozzle, where
$\mathrm{We}=2\rho U^2R_0/\gamma$ is the Weber number
\cite{deponte}. Since $\mathrm{We}^{1/2}=U/c$ by \eqref{eq:c}, that
distance is
\begin{equation}
L_{\rm b} = 26\,\frac{U}{c}\,R_0. \label{eq:Lb}
\end{equation}
The ratios $U/c$ in Table~\ref{tab:tech} are computed with
$\gamma=0.072$~N/m and $\rho=1000$~kg/m$^3$ for water, with
$\gamma=0.708$~N/m \cite{hardy} and $\rho=6077$~kg/m$^3$ \cite{assael}
for gallium at its melting point, and with $\gamma=0.556$~N/m and
$\rho=7014$~kg/m$^3$ \cite{schwaneke} for tin at its melting point. For the microjet of the
second row, \eqref{eq:Lb} gives $L_{\rm b}=14$~mm, and the reported
laminar length is about $10$~mm. The simulations of
Section~\ref{sec:sim} have $U/c=1.5$ and $L=24R_0$, and
\eqref{eq:Lb} gives $L_{\rm b}=39R_0$; the simulated jet pinches off
within $24R_0$ because its initial bump is $10\%$ of the radius.

\begin{table*}[t]
\centering
\caption{Liquid jets in technology. A dash marks a quantity that the
source does not give. The diameter in the first row is computed from
the flow rate $35\,\mu$L/min and the speed.}
\label{tab:tech}
\small
\begin{tabular}{p{3.9cm}p{1.7cm}p{2.1cm}p{1.3cm}p{2.1cm}l}
\hline
Technology & Diameter & Speed & $U/c$ & Intact length & Source \\
\hline
Sample delivery for X-ray lasers, gas-focused water jet
 & $8$--$9\,\mu$m & $9$--$13$ m/s & $3$--$4.5$ & --- & \cite{doak} \\
Water microjet in vacuum, photoelectron spectroscopy
 & $28\,\mu$m & $60$ m/s & $37$ & $10$ mm & \cite{he} \\
Water-jet-guided laser
 & $20$--$150\,\mu$m & --- & --- & $1000$ diameters
 & \cite{perrottet,lwjpatent} \\
Needle-free injection
 & $30$--$560\,\mu$m & $100$--$200$ m/s & $65$--$560$ & --- & \cite{schramm} \\
Liquid-gallium-jet X-ray anode
 & $30\,\mu$m & $20$ m/s & $10$ & --- & \cite{otendal08} \\
Liquid-tin-jet X-ray anode
 & $30\,\mu$m & $60$ m/s tested, $500$ m/s required & $37$, $310$ & --- & \cite{otendal05} \\
\hline
\end{tabular}
\end{table*}

\subsection{Bridges}

The liquid bridge is the model of the molten zone in the floating-zone
technique of crystal growth \cite{meseguer,marston01}. Without
control, a cylindrical bridge breaks when its length exceeds its
circumference, $L>2\pi R_0$. The bridges of the Marangoni experiments
on the International Space Station, with discs of diameter $30$~mm,
have lengths up to $60$~mm, that is, $L\le4R_0$, below that limit
\cite{meis}. Bridges longer than the limit have been held in
experiments by feedback that acts along the whole surface of the
bridge: by acoustic radiation pressure, up to $L=8.6\,R_0$
\cite{marrlyon97}, and by electrostatic stresses on conducting bridges
\cite{marrlyon00}. The feedback of this paper acts at one disc only.
The computation of Section~3.2 is for $L=8\,R_0$.

\section{Conclusions}

In the complex variables $\chi=w+je$ and $\hat\chi=w-je$, the
inviscid model is \eqref{eq:chi}, \eqref{eq:chihat}: two Schr\"odinger
equations with dispersion of opposite signs, coupled by a term of
order zero, which is the destabilizing pressure. This is the form of
a $2\times2$ heterodirectional hyperbolic system, with dispersion in
place of transport. The hyperbolic design was generalized from one
pair to $n+1$ equations with one input \cite{dvk13}, and that
generalization was applied to water over a bed of sediment
\cite{diagne} and to traffic of two classes of vehicles \cite{byk}.
All three are generalizations of Volterra backstepping. With
dispersion in place of transport, what is needed is a generalization
of Fredholm backstepping: it is natural to ask whether the design of
this paper admits a generalization of the same kind, to $N$ coupled
equations
\begin{equation}
\begin{aligned}
\partial_t\chi_i + U_i\partial_x\chi_i ={}& -jd_i\,\partial_{xx}\chi_i\\
&+ \sum_{l=1}^{N}\big(c_{il}\chi_l+\hat c_{il}\hat\chi_l\big),
\end{aligned}
\label{eq:Npairs}
\end{equation}
$i=1,\dots,N$, with their conjugates and with inputs at one boundary.
In the two hyperbolic applications a
second medium shares the domain of the first: sediment under the
water, trucks among cars. A jet with a shell of a second liquid around
the liquid core is of this kind; such a compound jet has two
interfaces and two capillary modes \cite{chauhan,sanz}. Whether its
one-dimensional model has the form \eqref{eq:Npairs} has not been
examined here. One difference from the hyperbolic case is to be
expected. The eigenvalues of \eqref{eq:Npairs} would form $N$
sequences near $\pm jd_i(\pi n/L)^2$, and the design may require more
inputs than the two of this paper, possibly one for each sequence.

\appendix
\section{Proof of Lemma~\ref{lem:high}}

Throughout, $\mu=0$, the spaces are complex, and
$C_0(e,w)=(0,e)$, so that $\|C_0\|=1$. For each operator below, the
equation $(s-A)X=f$ is a linear system of ordinary differential
equations of order four with four boundary conditions; it is uniquely
solvable when $s$ is not an eigenvalue, and no eigenvalue has real part
larger than $\frac12$ by Lemma~\ref{lem:energy}. The spectra therefore
consist of eigenvalues, and the resolvents are compact.

\subsection{Two cited theorems}

\emph{Theorem of Guo and Yu} \cite[Theorem 1]{guoyu}. Let
$\mathcal{L}$ be a densely defined operator with compact resolvent in a
Hilbert space, and let $\{f_n\}_{n\ge1}$ be a Riesz basis. If there are
$N_1\ge0$ and generalized eigenvectors $\{g_n\}_{n>N_1}$ of
$\mathcal{L}$ with $\sum_{n>N_1}\|f_n-g_n\|^2<\infty$, then: (i) there
are $M>N_1$ and generalized eigenvectors $\{g_{n0}\}_{n\le M}$ of
$\mathcal{L}$ such that $\{g_{n0}\}_{n\le M}\cup\{g_n\}_{n>M}$ is a
Riesz basis; (ii) the spectrum of $\mathcal{L}$ consists of the
eigenvalues of these vectors, counted with algebraic multiplicity;
(iii) if the eigenvalues of $g_n$ are distinct for large $n$, then all
but finitely many of them are algebraically simple.

\emph{Theorem of Schwartz} \cite[Theorem 1, Corollary 1b$'$, Lemma 21,
and Corollary 1 of Theorem 3]{schwartz}. Let $\mathcal{T}$ be an
operator with compact resolvent in a Hilbert space whose root vectors
form a Riesz basis. Let all but finitely many of its eigenvalues
$\lambda_n$ be algebraically simple, and let the distances $d_n$ from
$\lambda_n$ to the rest of the spectrum satisfy
$\sum_nd_n^{-2}<\infty$. Then, for every bounded operator
$\mathcal{C}$: the operator $\mathcal{T}+\mathcal{C}$ has compact
resolvent; its root vectors form a Riesz basis; all but finitely many
of its eigenvalues are algebraically simple; there is $K$ such that the
eigenvalues of $\mathcal{T}+\mathcal{C}$ of large modulus are within
the distance $K\|\mathcal{C}\|$ of the spectrum of $\mathcal{T}$; and for large $n$
the disc $|\lambda-\lambda_n|<d_n/2$ contains one eigenvalue of
$\mathcal{T}+\mathcal{C}$. The theorem is stated in \cite{schwartz}
for spectral operators whose spectral projections sum to the identity;
in a Hilbert space, for an operator with compact resolvent, that
property is the Riesz basis property of the root subspaces, by the
theorem of Lorch, Mackey, and Wermer quoted there.

\subsection{Bounded perturbation of operator with separated eigenvalues}

Let $A_{\rm r}$ have compact resolvent and a Riesz basis of root
vectors, with eigenvalues $\sigma_n^{\rm r}$, $|n|>N_0$, that are simple and
satisfy
\begin{equation}
\Big|\,\sigma_n^{\rm r} - j\,\mathrm{sgn}(n)\Big(\frac{\pi(|n|+\theta)}{L}\Big)^2\Big|
\le C, \label{eq:ref-asym}
\end{equation}
and with finitely many other eigenvalues. Let $A=A_{\rm r}+C_0$. By
\eqref{eq:ref-asym}, consecutive $\sigma_n^{\rm r}$ are at the distance
$d_n=2\pi^2|n|/L^2+O(1)$, so $\sum_nd_n^{-2}<\infty$, and the theorem
of Schwartz applies with $\mathcal{T}=A_{\rm r}$ and
$\mathcal{C}=C_0$. The root vectors of $A$ form a Riesz basis, and all
but finitely many eigenvalues of $A$ are simple. For large $|n|$ the
disc $|s-\sigma_n^{\rm r}|<d_n/2$ contains one eigenvalue $\sigma_n$ of $A$,
and $|\sigma_n-\sigma_n^{\rm r}|\le K$, because $\sigma_n^{\rm r}$ is the only
eigenvalue of $A_{\rm r}$ in that disc. This proves items 1 and 2 of
Lemma~\ref{lem:high}, once $A_{\rm r}$ is exhibited with
$\theta=-\frac14$ for the jet and $\theta=\frac12$ for the bridge.

\subsection{Reference operator for bridge}

For the bridge, $A_{\rm r}(e,w)=(-w'',e'')$ with $w=w'=0$ at both
boundaries. Two integrations by parts give $A_{\rm r}^*=-A_{\rm r}$, so the
eigenvectors form an orthonormal basis. Elimination of $e$ gives
$s^2w=-w''''$ with clamped boundaries. The nonzero eigenvalues are
$\pm j\beta_n^2$ with $\cos(\beta_nL)\cosh(\beta_nL)=1$, they are
simple, $\beta_nL=(n+\frac12)\pi+O(e^{-n\pi})$, and zero is an
eigenvalue with the eigenvectors $(1,0)$ and $(x,0)$. This is
\eqref{eq:ref-asym} with $\theta=\frac12$.

\subsection{Reference operator for jet}

Let $\chi=w+je$ and $\hat\chi=w-je$. The system \eqref{eq:e},
\eqref{eq:w} is
\begin{subequations}
\begin{align}
\chi_t &= -U\chi_x - j\chi_{xx} + \frac{\chi-\hat\chi}{2j},
\label{eq:chi}\\
\hat\chi_t &= -U\hat\chi_x + j\hat\chi_{xx} + \frac{\chi-\hat\chi}{2j},
\label{eq:chihat}
\end{align}
\end{subequations}
and $A_{\rm r}$ is $A$ without the last terms of \eqref{eq:chi},
\eqref{eq:chihat}.

\emph{Eigenvalues.} Let $s=j\omega$ with $\mathrm{Re}\,\omega\ge0$ and
$|\omega|$ large, $z=(\omega+U^2/4)^{1/2}$ and $\tau=(\omega-U^2/4)^{1/2}$
with positive real parts. The solutions of $A_{\rm r}X=sX$ that satisfy
\eqref{eq:bc3}, \eqref{eq:bc4}, and \eqref{eq:bc1} with $u_2=0$ are the
multiples of
\begin{subequations}
\begin{align}
\chi(x) &= e^{jUx/2}\Big[\cos z(L-x) + \frac{jU}{2z}\sin z(L-x)\Big],
\label{eq:chi-n}\\
\hat\chi(x) &= -\chi(0)\,e^{-jUx/2}\,
\frac{e^{-\tau x}+\epsilon e^{\tau x}}{1+\epsilon},
\label{eq:chihat-n}\\
\epsilon &= e^{-2\tau L}\,\frac{\tau+jU/2}{\tau-jU/2}.
\label{eq:epsilon}
\end{align}
\end{subequations}
Condition \eqref{eq:bc2} with $u_1=0$ is
$\chi'(0)+\hat\chi'(0)-jU(\chi(0)-\hat\chi(0))=0$, which with
\eqref{eq:chi-n}, \eqref{eq:chihat-n} is the characteristic equation
\begin{equation}
\tan(zL) = \frac{\frac{3jU}{2}-\tilde\tau}
{z+\frac{U^2}{2z}+\frac{jU\tilde\tau}{2z}}, \qquad
\tilde\tau = \tau\,\frac{1-\epsilon}{1+\epsilon}. \label{eq:char}
\end{equation}
Since $\mathrm{Re}\,\tau\ge c|z|$, $\epsilon$ is exponentially small, and
the right side of \eqref{eq:char} is $-1+g(z)$ with $|g(z)|\le C/|z|$.
Let $z_n^0=(n-\frac14)\pi/L$. For fixed small $r>0$,
$|\tan(zL)+1|\ge Lr$ on $|z-z_n^0|=r$, and $|\tan(zL)+1|\ge c(r)>0$
outside these discs, including $|\mathrm{Im}\,z|\to\infty$, where
$\tan(zL)\to\pm j$. By Rouch\'e's theorem, for large $n$ the equation
\eqref{eq:char} has one root $z_n$ in the disc, it is simple,
$|z_n-z_n^0|\le C/n$, and there are no other roots of large modulus.
The eigenvalues of large modulus in the upper half-plane are therefore
\begin{equation}
\sigma_n^{\rm r} = j\Big(z_n^2-\frac{U^2}{4}\Big), \qquad
\big|\sigma_n^{\rm r} - j(z_n^0)^2\big| \le C, \label{eq:qn}
\end{equation}
each with a one-dimensional eigenspace, and those in the lower
half-plane are their conjugates. This is \eqref{eq:ref-asym} with
$\theta=-\frac14$.

\emph{Riesz basis.} For $U=0$ the operator $A_{\rm r}$ of the jet
satisfies $A_{\rm r}^*=-A_{\rm r}$, by two integrations by parts with
$w(0)=w'(0)=0$ and $w'(L)=e'(L)=0$, so its normalized eigenvectors
$\{f_n\}$ form an orthonormal basis; for large $n$ they are given by
\eqref{eq:chi-n}, \eqref{eq:chihat-n} with $U=0$ and with the roots
$z_n^{00}$ of \eqref{eq:char} for $U=0$,
$|z_n^{00}-z_n^0|\le Ce^{-cn}$. The map
$\Theta(\chi,\hat\chi)=(e^{-jUx/2}\chi,e^{jUx/2}\hat\chi)$ is unitary.
For $U>0$, the first component of $\Theta$ applied to
\eqref{eq:chi-n} differs from $\cos z_n^{00}(L-x)$ by at most $C/n$
uniformly in $x$, because $|z_n-z_n^{00}|\le C/n$ and the sine term has
the factor $U/(2z_n)$. The second components have norms of order
$n^{-1/2}$ and differ by at most $Cn^{-3/2}$ in norm, because
$|\tau_n-z_n^{00}|\le C/n$ and $|\chi(0)-\cos z_n^{00}L|\le C/n$. The
norms of both eigenvectors are $(L/2)^{1/2}+O(n^{-1/2})$. Hence the
normalized eigenvectors of $\Theta A_{\rm r}\Theta^{-1}$ differ from
$f_n$ by at most $C/n$, the differences are square summable, and the
theorem of Guo and Yu gives a Riesz basis of root vectors of
$A_{\rm r}$, by its item (i), and the simplicity of $\sigma_n^{\rm r}$ for
large $|n|$, by its item (iii).

\subsection{Operator without pressure term}

In item 4 of Lemma~\ref{lem:high}, the Riesz basis, the simplicity of
$\sigma_n^{\rm r}$ for large $|n|$, and
$|\sigma_n-\sigma_n^{\rm r}|\le K$ are shown above, and so is the
statement for the bridge.

\emph{Equal multiplicity.} By the Riesz basis property,
$\|(s-A_{\rm r})^{-1}\|\le M_{\rm r}/\delta(s)$ for $s$ of large
modulus, with $\delta(s)$ the distance from $s$ to the spectrum of
$A_{\rm r}$. By \eqref{eq:ref-asym} there are circles $|s|=r$, with
$r\to\infty$, on which $\delta(s)>2M_{\rm r}$. On such a circle
$s-A_{\rm r}-tC_0$ is invertible for $0\le t\le1$, so the Riesz
projection of $A_{\rm r}+tC_0$ for the circle is continuous in $t$ and
has constant rank.

\emph{One eigenvector for jet.} In $A_{\rm r}X=sX$ the equations for
$\chi$ and $\hat\chi$ are not coupled, and \eqref{eq:bc3},
\eqref{eq:bc4} are $\chi'(L)=\hat\chi'(L)=0$, so the solutions that
satisfy these conditions are the pairs $(\alpha\chi_1,\beta\hat\chi_1)$
with fixed nonzero $\chi_1$, $\hat\chi_1$. If an eigenvalue had two
independent eigenvectors, \eqref{eq:bc1} and \eqref{eq:bc2} with zero
inputs would hold for all $\alpha$, $\beta$, which gives
$\chi_1(0)=\chi_1'(0)=0$ and $\chi_1=0$. For $U>0$, zero is not an
eigenvalue of $A_{\rm r}$ on the components $(e,w)$, by the proof of
Lemma~\ref{lem:zero} with $e''+U^2e=0$, so the eigenvalue zero of the
component $a$ has one independent eigenvector.

\subsection{Boundary values of adjoint eigenvectors}

Let $n>N$, $\sigma=\sigma_n=j\omega$, and $\psi=(p,q)$ the eigenvector
of $A^*$ of item 3; $\|\psi\|$ is bounded above and below, uniformly
in $n$, by the Riesz basis property. Let $m=|\sigma|^{1/2}$, so that
$m=\pi n/L+O(1)$ by \eqref{eq:asym}. By \eqref{eq:adjoint}, the
solutions of $A^*\psi=\bar\sigma\psi$ are the combinations of
$(1,\vartheta_i)^{\!\top}e^{r_ix}$ with
\begin{equation}
r^4 + r^2 + y^2 = 0, \qquad y = Ur-\bar\sigma, \qquad
\vartheta = \frac{r^2}{y}. \label{eq:quartic}
\end{equation}
Since $(r^2+\frac12)^2=\frac14-y^2$, the four roots satisfy
$r^2=\pm jy-\frac12+O(m^{-2})$, hence
\begin{equation}
\begin{aligned}
r_{1,2} &= \pm jm + O(1), &\quad \vartheta_{1,2} &= j + O(m^{-2}),\\
r_{3,4} &= \mp m + O(1), &\quad \vartheta_{3,4} &= -j + O(m^{-2}).
\end{aligned}
\label{eq:roots}
\end{equation}
Write
\begin{equation}
\psi(x) = \sum_{i=1}^3c_i\begin{pmatrix}1\\ \vartheta_i\end{pmatrix}e^{r_ix}
 + c_4\begin{pmatrix}1\\ \vartheta_4\end{pmatrix}e^{r_4(x-L)}.
\label{eq:psi-exp}
\end{equation}

\emph{Conditions at $x=L$.} For the jet, the conditions
$q'(L)=-Up(L)$, $p'(L)=Uq(L)$ combine to
\begin{equation}
\begin{gathered}
\sum_{i=1}^4c_i\,E_i\,(1+j\vartheta_i)(r_i+jU) = 0, \\
E_i = e^{r_iL}\ (i\le3), \quad E_4=1.
\end{gathered}
\label{eq:atL}
\end{equation}
By \eqref{eq:roots}, $1+j\vartheta_i=O(m^{-2})$ for $i=1,2$ and
$1+j\vartheta_i=2+O(m^{-2})$ for $i=3,4$, $|E_{1,2}|\le C$, and
$|E_3|\le Ce^{-mL}$. Hence $|c_4|\le C(|c_1|+|c_2|+|c_3|)$. For the
bridge, $q(L)=0$ gives the same bound directly.

\emph{Conditions at $x=0$.} The term with $c_4$ and its derivative are
of size $Cme^{-mL}|c_4|$ at $x=0$. With \eqref{eq:roots}, the
conditions $q(0)=0$ and $q'(0)=0$ give
\begin{equation}
\begin{aligned}
c_3 &= c_1+c_2 + O\big(m^{-2}|c|\big), \\
r_1c_1+r_2c_2 &= r_3c_3 + O\big(m^{-1}|c|\big),
\end{aligned}
\label{eq:at0}
\end{equation}
with $|c|=|c_1|+|c_2|+|c_3|$, and therefore
$j(c_1-c_2)+(c_1+c_2)=O(m^{-1}|c|)$, that is,
\begin{equation}
c_1 = jc_2 + O\big(m^{-1}|c|\big), \qquad
|c_3| = \sqrt2\,|c_2|\,\big(1+O(m^{-1})\big). \label{eq:c123}
\end{equation}
By \eqref{eq:at0},
\begin{equation}
\begin{aligned}
p'(0) &= r_1c_1+r_2c_2+r_3c_3 + O\big(me^{-mL}|c|\big) \\
 &= 2r_3c_3 + O\big(m^{-1}|c|\big), \\
p(0) &= 2c_3 + O\big(m^{-2}|c|\big).
\end{aligned}
\label{eq:pprime}
\end{equation}

\emph{Normalization.} The terms $i=3,4$ of \eqref{eq:psi-exp} have
norms at most $Cm^{-1/2}|c|$. For $i=1,2$,
$e^{-CL}\le|e^{r_ix}|\le e^{CL}$, and $r_1+\bar r_2=2jm+O(1)$, so the
integral of the product of the two terms is $O(m^{-1}|c|^2)$. With
\eqref{eq:c123}, $c|c_2|\le\|\psi\|\le C|c_2|$. Hence $|c_2|$ is
bounded above and below, and \eqref{eq:pprime}, \eqref{eq:c123},
\eqref{eq:roots} give \eqref{eq:pn}. The case $n<-N$ is the conjugate.

\paragraph*{Acknowledgment.}
The author's problems, ideas, and results were developed with the
assistance of Claude and ChatGPT in final theorem formulation, proofs,
and drafting throughout the paper, under the author's correction and
complete verification.

\end{document}